\documentclass[11pt]{article}

\usepackage[hidelinks]{hyperref}
\usepackage{orcidlink,thumbpdf,lmodern}
\usepackage{amsmath,amssymb}
\usepackage{bm}
\usepackage{booktabs} 

\usepackage[utf8]{inputenc}
\usepackage[T1]{fontenc}
\usepackage{graphicx} 
\usepackage[a4paper, top=2.5cm, bottom=2.5cm, left=2.5cm, right=2.5cm]{geometry}

\usepackage{placeins}
\usepackage{microtype}
\makeatletter
\@ifclassloaded{jss}{}{%
  \usepackage[T1]{fontenc}
  \usepackage[authoryear,round]{natbib}
  \bibliographystyle{jss}
  \bibpunct{(}{)}{;}{a}{}{,}
  \usepackage{graphicx}
  \usepackage{fancyvrb}
  \usepackage{upquote}

  \DefineVerbatimEnvironment{CodeInput}{Verbatim}{fontshape=sl}
  \DefineVerbatimEnvironment{CodeOutput}{Verbatim}{}
  \DefineVerbatimEnvironment{Code}{Verbatim}{}
  \newenvironment{CodeChunk}{}{}

  \newcommand\code{\bgroup\@makeother\_\@makeother\~\@makeother\$\@codex}
  \def\@codex#1{{\normalfont\ttfamily\hyphenchar\font=-1 #1}\egroup}
  \newcommand{\pkg}[1]{{\fontseries{m}\fontseries{b}\selectfont #1}}
  \let\proglang=\textsf
  \newcommand{\email}[1]{\href{mailto:#1}{\normalfont\texttt{#1}}}

  \newcommand{\Address}[1]{\def\@JSSaddress{#1}}
  \newcommand{\Abstract}[1]{\def\@JSSabstract{#1}}
  \newcommand{\Keywords}[1]{\def\@JSSkeywords{#1}}
  \newcommand{\Plainkeywords}[1]{\def\@JSSplainkeywords{#1}}
  \newcommand{\Plaintitle}[1]{\def\@JSSplaintitle{#1}}
  \newcommand{\Shorttitle}[1]{\def\@JSSshorttitle{#1}}
  \newcommand{\Plainauthor}[1]{\def\@JSSplainauthor{#1}}
  \renewcommand{\And}{\and}

  \date{}
  \AtBeginDocument{%
    \maketitle
    \begin{abstract}\@JSSabstract\end{abstract}%
    \noindent\textit{Keywords}: \@JSSkeywords.\par\medskip
  }
}
\makeatother
\makeatletter
\@ifundefined{endappendix}{}{}
\makeatother

\newcommand{\class}[1]{`\code{#1}'}
\newcommand{\fct}[1]{\code{#1()}}

\author{Jacopo Rodeschini~\orcidlink{0000-0003-0918-3766}\\University of Bergamo \And Lorenzo Tedesco~\orcidlink{0000-0002-2273-3577}\\University of Bergamo \And Philipp Otto~\orcidlink{0000-0002-9796-6682}\\University of Glasgow}

\title{geossm: A Python Package for Multivariate Spatio-Temporal Process Modelling}
\Shorttitle{geossm: Multivariate Spatio-Temporal Process Modelling}

\Address{
  Jacopo Rodeschini, Lorenzo Tedesco \\
  Department of Economics\\
  University of Bergamo\\
  Via dei Caniana 2\\
  24127, Bergamo, Italy\\
  E-mail: \email{jacopo.rodeschini@unibg.it}, \email{lorenzo.tedesco@unibg.it}\\
  \\
  Philipp Otto \\
  School of Mathematics and Statistics \\
  University of Glasgow \\
  Glasgow G12 8QQ, Scotland, United Kingdom \\
  
}

\Abstract{
Modelling modern spatio-temporal data, such as remote-sensing observations, requires a scalable computational framework that can accommodate complex dependence structures. We develop \pkg{geossm}, a \proglang{Python} package implementing a low-rank Gaussian state-space model (LR-SSM) for multivariate spatio-temporal processes. The package embeds the Stochastic Partial Differential Equation (SPDE) approach in a state-space framework to approximate spatial dependence on a coarse triangulation of the spatial domain, yielding a scalable Kalman filter while preserving the model's physical interpretation. Parameters are estimated by maximum likelihood using the expectation--maximisation (EM) algorithm. The package relies on \pkg{JAX} for numerical computation, automatic differentiation and just-in-time (JIT) compilation, so the same code runs on CPU, GPU or TPU backends. Estimation, goodness of fit and dynamic kriging are demonstrated in two case studies on ground-level air quality in Italy: a univariate $\mathrm{PM}_{10}$ model and a bivariate $\mathrm{PM}_{10}$--$\mathrm{PM}_{2.5}$ model.
}

\Plainkeywords{state-space models, SPDE approach, large data sets, spatio-temporal processes, Python}

\begin{document}

\section[Introduction]{Introduction} \label{sec:intro}
Multivariate data indexed by spatial coordinates have become ubiquitous in geophysics, ecology, environmental science and climate science. Such data are often high-dimensional (e.g., remote-sensing products and dense monitoring networks) and exhibit spatial, temporal and cross-variable dependence that statistical models should exploit when predicting over a region of interest \citep{wikle2019spatio}. Most approaches rely on Gaussian processes \citep[GP;][]{williams2006gaussian, cressie2015statistics}. With $n$ locations and $T$ time points, however, exact GP inference requires factorising an $nT \times nT$ covariance matrix, at a cost of $\mathcal{O}(n^3T^3)$, which is prohibitive for contemporary spatio-temporal applications (e.g., in climate, health, engineering and econometrics). Scalable representations of the dependence structure are therefore essential.

Many such models can be written as a spatial random effects model \citep{cressie2008fixed}, in which a latent zero-mean GP models the spatio-temporal correlation. Models and packages differ in how this latent GP is specified (e.g., through a covariance function, a sparse precision matrix, a basis expansion or a dynamic equation) and in how inference is made scalable. Spatial statistics broadly comprises two areas: geostatistics, which models a spatially continuous process observed at point-referenced or areal supports, and point-pattern analysis, which models the event locations themselves. This paper focuses on point-referenced geostatistics; software for areal and point-pattern data, such as \pkg{spdep} \citep{bivand2018comparing}, \pkg{CARBayes} \citep{lee2013carbayes} and \pkg{spatstat} \citep{baddeley2005spatstat}, falls outside our scope. Within this setting, the paragraphs below review three broad approaches that follow from these choices: geostatistical models, scalable approximations and spatio-temporal dynamic models.

\textit{Geostatistical models.} If the GP has a parametric covariance function, prediction reduces to kriging \citep{cressie2003spatial}. \pkg{gstat} \citep{pebesma2004gstat, graler2016gstat} and \pkg{GSTools} \citep{muller2022gstools} provide variogram fitting and (co-)kriging in \proglang{R} and \proglang{Python}, respectively. \pkg{spBayes} \citep{finley2015spbayes} fits univariate and multivariate spatial models by MCMC, and \pkg{mgcv} \citep{wood2017generalized} represents the GP by penalised splines, which are equivalent to Gaussian random effects whose precision matrix is proportional to the penalty matrix.

\textit{Scalable approximations.} Exact GP inference costs $\mathcal{O}(n^3T^3)$ and therefore is replaced by approximations. These include predictive processes \citep{banerjee2008gaussian}; fixed-rank kriging \citep[FRK;][]{cressie2008fixed}, which uses a linear combination of $R \ll n$ basis functions with random weights; the SPDE approach \citep{lindgren2011explicit}, which represents a Mat\'ern GP by a Gaussian Markov random field (GMRF) on a finite-element mesh; covariance tapering \citep{furrer2006covariance}; and Vecchia-type approximations \citep{vecchia1988estimation, datta2016hierarchical}, which factorise the joint density into conditionals on small neighbourhoods. These are implemented in \pkg{spBayes}, \pkg{FRK} \citep{FRK1, FRK2}, \pkg{R-INLA} \citep{rue2009approximate, lindgren2015bayesian}, \pkg{sdmTMB} \citep{anderson2022sdmtmb}, \pkg{GpGp} \citep{guinness2021gaussian} and \pkg{spNNGP} \citep{finley2022spnngp}; a benchmark of several of these methods is given by \citet{heaton2019case}. 

\textit{Spatio-temporal dynamic models.} \citet{cameletti2013spatio} combined an SPDE spatial field with autoregressive temporal dynamics, and \citet{lindgren2024diffusion} derived non-separable Mat\'ern fields from a diffusive SPDE, implemented in \pkg{INLAspacetime}. Alternatively, the data can be treated as a multiple time series \citep{kyriakidis1999geostatistical} and modelled using a state-space model \citep[SSM;][]{ssmodel, xu2007estimation} which describes how the latent field evolves in time. SSMs handle multiple variables, heterogeneous networks \citep{wackernagel2003multivariate} and missing data naturally, and have been widely used in spatio-temporal modelling \citep{cressie2010fixed, fasso2011maximum, calculli2015maximum, rodeschini2024scenario}. \pkg{D-STEM} \citep{finazzi2015d, FinazziDSTEMv2} implements multivariate SSMs in \proglang{MATLAB} with EM-based maximum likelihood estimation. General SSM packages for \proglang{R} and \proglang{Python} (\pkg{KFAS} \citep{helske2017kfas}, \pkg{MARSS} \citep{holmes2012marss} and \pkg{Dynamax} \citep{linderman2025dynamax}) provide filtering and smoothing, but no spatial low-rank component.

\textit{Contribution.} Few packages combine multivariate spatio-temporal modelling with scalability to large data: the low-rank and SPDE implementations are almost all in \proglang{R}, and \pkg{D-STEM} requires a proprietary environment. We fill this gap with \pkg{geossm} (Geostatistics with State-Space Models), a \proglang{Python} package implementing the multivariate low-rank SSM with the SPDE approach \citep[LR-SSM;][]{rodeschini2026multivariate}. In particular, \pkg{geossm} (i)~fits multivariate responses observed on heterogeneous networks; (ii)~handles missing data without imputation; (iii)~is built on \pkg{JAX}, so the same code runs on CPU, GPU or TPU; (iv)~has a modular class hierarchy, so new SSM variants (e.g., heteroskedastic or non-Gaussian observation equations) can be added without re-implementing inference; and (v)~provides a built-in, density-driven mesh builder that allocates the low-rank budget according to the observed station density and returns a mesh ready for the SPDE covariance. Version 3.0.1 is available from PyPI (\code{pip install geossm}; see Appendix \ref{app:env} for installation and the computational environment), is released under the MIT license and is documented at \url{https://jacopoRodeschini.github.io/geossm/}; the source code is hosted at \url{https://github.com/jacopoRodeschini/geossm}. 

The remaining part of the paper is organised as follows. We first introduce the LR-SSM and its statistical inference framework in Section~\ref{sec:lrssm_model}. Section~\ref{sec:software} then describes the main classes and methods implemented in \pkg{geossm}. Two case studies demonstrate how to use the package. The first uses $\mathrm{PM}_{10}$ concentration data from Italy to illustrate model specification and estimation in Section~\ref{sec:casestudy1}. The second shows how to model $\mathrm{PM}_{10}$ and $\mathrm{PM}_{2.5}$ concentrations jointly and predict both at unobserved locations in Section~\ref{sec:case_study_2}. We conclude by summarising the main contributions and outlining plans for further development of the package in Section~\ref{sec:conclusion}.


\section{The low-rank state-space model} \label{sec:lrssm_model}

The LR-SSM is a two-stage hierarchical model: a measurement equation explains the observed variability, and a state equation models its spatio-temporal correlation. Let $\bm{y}(\bm{s},t) = (y_1(\bm{s},t), \dots, y_p(\bm{s},t))'$ denote a $p$-variate spatio-temporal process defined over spatial locations $\bm{s} \in \Omega \subset \mathbb{R}^2$ and discrete time points $t = 1, \dots, T$. Let $\mathcal{G} = \{\mathcal{V}, \mathcal{E}\}$ denote the discretisation of $\Omega$, where $\mathcal{V}$ and $\mathcal{E}$ represent the sets of vertices and edges, respectively. The multivariate LR-SSM is defined as follows:
\begin{align}
           \bm{y}(\bm{s},t) &= \bm{x}(\bm{s},t)\bm{\beta} + \bm{W} \bm\Psi_R(\bm{s}) \bm{z}^R(\mathcal{V},t) + \bm{\epsilon}(\bm{s},t), \label{eq:lrssm_eq}\\
           \bm{z}^R(\mathcal{V}, t) &= \bm{F} \bm{z}^R(\mathcal{V}, t - 1) + \bm{\eta}(\mathcal{V},t) \label{eq:lrssm_state}, \qquad \text{with } \bm{z}^R(\mathcal{V}, 0) \sim \mathcal{N}(\bm \mu_0, \bm \Sigma_0)
\end{align}
where $\bm{\beta} = \operatorname{stack}(\bm \beta_1, \dots, \bm \beta_p)$ is the stacked vector of fixed-effect coefficients and $\bm{x}(\bm{s},t) = \operatorname{blockdiag}(\bm{x}_1(\bm{s},t), \dots, \bm{x}_p(\bm{s},t))$ is the corresponding block-diagonal covariate matrix. The $q$-variate latent process $\bm{z}^R(\mathcal{V},t) = ( \bm{z}_1^R(\mathcal{V},t),\dots, \bm{z}_q^R(\mathcal{V},t))$ captures the spatio-temporal dependence, with each component a GMRF on $\mathcal{G}$. Its dynamics are first-order Markovian, with transition matrix $\bm{F} = \operatorname{diag}(\bm f_1, \dots, \bm f_q)$, where $\bm f_i$ describes the temporal dynamics of $\bm{z}_i^R$. The matrix $\bm{W}\bm\Psi_R(\bm s)$ maps the state to the observation equation, and the $p$-variate measurement error $\bm{\epsilon}(\bm{s},t) = (\epsilon_1, \dots, \epsilon_p)$ is i.i.d.\ with $\epsilon_i \sim \mathcal{N}(0, \sigma^2_{\epsilon,i})$.

The spatial dependence enters through the innovation $\bm{\eta}(\mathcal{V},t) = (\bm \eta_1(\mathcal{V},t), \dots,\bm \eta_q(\mathcal{V},t))$, which is spatially correlated but independent across time and components. Each $\bm \eta_i(\mathcal{V}, t) \sim \mathcal{N}(\bm 0, \bm Q_i(\kappa_i))$ is a GMRF with precision matrix $\bm Q_i^{-1}(\kappa_i)$ built with the SPDE approach \citep{lindgren2011explicit}. The scale parameter $\kappa_i$ is related to the spatial range by $\theta_i = \sqrt{8}/\kappa_i$, with the Mat\'ern smoothness fixed at $\nu = 1$.

The model \eqref{eq:lrssm_eq}--\eqref{eq:lrssm_state} is parametrised by $\bm{\Pi} = (\bm{\beta}', \bm \sigma^2, \bm{f}', \operatorname{vect}(\bm{W})', \kappa_1, \dots, \kappa_q)'$. Inference on $\bm \Pi$ is obtained by maximum likelihood using an expectation--maximisation (EM) algorithm \citep{mclachlan2008algorithm}, which yields closed-form update formulas \citep[see][]{rodeschini2026multivariate}; the only exception is the scale $\kappa_i$, which is updated numerically.

\subsection{Prediction and dynamic mapping}\label{sec:prediction}
Given the MLE $\hat{\bm \Pi} = (\hat{\bm{\beta}}', \hat{\bm \sigma}^2, \hat{\bm{f}}', \operatorname{vect}(\hat{\bm{W}})', \hat{\kappa_1}, \dots, \hat{\kappa_q})'$, the plug-in predictions for the mean and its variance at a new site $\bm s_0 \in \Omega$ and time $t = 1, \dots, T$ are
\begin{align}
           \hat{\bm{y}}(\bm{s_0},t) &= \bm{x}(\bm{s_0},t)\hat{\bm{\beta}} + \hat{\bm W} \bm \Psi_R(\bm s_0) \hat{\bm z}_{t|T}(\mathcal{V}_R) \label{eq:prediction_mean_lssm}\\           
           \bm \Sigma_{\hat{\bm{y}}}(\bm{s_0},t) &= \hat{\bm W} \bm \Psi_R(\bm s_0) \operatorname{Var}[\hat{\bm z}_{t|T}(\mathcal{V}_R)] \bm \Psi_R(\bm s_0)' \hat{\bm W}' \label{eq:prediction_std_lssm},
\end{align}
where $\hat{\bm z}_{t|T}(\mathcal{V}_R)$ is the smoothed state at time $t$, with variance $\operatorname{Var}[\hat{\bm z}_{t|T}(\mathcal{V}_R)]$ given by the Kalman smoother covariance $\bm P_{t|T}$; $\hat{\bm{\beta}}$ and $\hat{\bm W}$ are the MLEs of $\bm \beta$ and $\bm W$. Eq.~\eqref{eq:prediction_mean_lssm} results in the best linear unbiased predictor (BLUP) \citep{stein1999interpolation} and relies only on linear algebra, at a cost $\mathcal{O}(RT)$; Eq.~\eqref{eq:prediction_std_lssm} gives the corresponding prediction variance. Prediction is available only at time points of the fitted period, because the smoothed state exists only there; Appendix~\ref{app:back_transformation} describes prediction on transformed variables.

\subsection{Predictive performance and model selection}
\label{sec:model_validation}

Model performance is assessed with the root mean squared error (RMSE) and the likelihood-based Akaike (AIC) and Bayesian (BIC) information criteria. Let $\mathcal{S} = \{\bm s_1, \dots, \bm s_n\}$ denote $n$ monitored (or held-out validation) sites and $t = 1, \dots, T$ the observed time points, and let $e_j(\bm s_i, t) = y_j(\bm s_i,t) - \hat{y}_j(\bm s_i,t)$ be the prediction error for the $j$-process, with $\hat y_j(\bm s_i, t)$ from Eq.~\eqref{eq:prediction_mean_lssm}. The RMSE can be aggregated globally or along the spatial or temporal dimension,
\begin{align}
    \text{RMSE}_{j, total} &= \sqrt{\dfrac{1}{nT}\sum_{i=1}^{n}\sum_{t=1}^{T} e_j(\bm s_i,t)^2},  
    \label{eq:rmse_global}\\[4pt]
    \text{RMSE}_{j, space}(\bm s_i) &= \sqrt{\dfrac{1}{T}\sum_{t=1}^{T} e_j(\bm s_i,t)^2}, \label{eq:rmse_spatial}\\[4pt]
    \text{RMSE}_{j, time}(t) &= \sqrt{\dfrac{1}{n}\sum_{i=1}^{n} e_j(\bm s_i,t)^2}, \label{eq:rmse_temporal}
\end{align}
where the sums run over the non-missing observations only. $\text{RMSE}_{j, total}$ summarises overall predictive accuracy, while $\text{RMSE}_{j, space}$ and $\text{RMSE}_{j, time}$ return $n$ site-specific and $T$ time-specific values, respectively, which help diagnose spatial hotspots of poor fit or periods of degraded performance. Model selection (e.g., comparing specifications of the mean structure $\bm x(\bm s,t)\bm \beta$ or the number of basis functions $R$) is based on the AIC and BIC, computed from the maximised log-likelihood $\ell(\hat{\bm \Pi})$, 
\begin{align}
    \text{AIC} &= 2\,|\bm \Pi| - 2\,\ell(\hat{\bm \Pi}) \label{eq:aic}\\
    \text{BIC} &= |\bm \Pi|\log(n_{\text{obs}}) - 2\,\ell(\hat{\bm \Pi}) \label{eq:bic},
\end{align}
where $|\bm \Pi|$ is the number of free parameters (the initial state $\bm \mu_0$ and $\bm\Sigma_0$ are treated as nuisance parameters and not counted, and fixed parameters are excluded) and $n_{\text{obs}} \leq nT$ is the number of observed values used to fit the model. Both criteria penalise model complexity, with the BIC applying a stronger penalty for large sample sizes; lower values indicate a preferable trade-off between goodness-of-fit and parsimony.

\subsection{Variance-covariance matrix estimation}\label{sec:vcov}

The EM algorithm provides a point estimate but no uncertainty information. Building on \citet{shumway2000time}, \pkg{geossm} estimates the covariance matrix of $\hat{\bm\Pi}$ from the Hessian of the log-likelihood after convergence. Under standard regularity conditions \citep[see][]{rodeschini2026multivariate}, including identifiability of $\bm\Pi$ and differentiability of the likelihood, the MLE is asymptotically normal \citep{jensen1999asymptotic}:
\begin{equation}
  \sqrt{n_{\text{obs}}}\,(\hat{\bm \Pi}-\bm \Pi_0)
  \;\xrightarrow{\,d\,}\;
  \mathcal{N}\!\left(\bm{0},\, \bm{\mathcal{I}}^{-1}(\bm \Pi_0)\right),
\end{equation}
where $\bm{\mathcal{I}}(\bm \Pi_0)$ is the per-observation information matrix, i.e., minus the Hessian of the marginal log-likelihood $\ell(\bm \Pi)=\log p(\bm y_{1:T}\mid\bm X_{1:T};\bm\Pi)$, divided by $n_{\text{obs}}$, evaluated at $\bm\Pi_0$. Because $\ell$ is computed by the Kalman filter as a composition of differentiable \pkg{JAX} operations, its second derivatives are obtained exactly by automatic differentiation. The observed information is
\[
  \widehat{\bm{\mathcal{I}}} = -\frac{\partial^2 \ell(\bm \Pi)}{\partial \bm \Pi\,\partial \bm \Pi'}\bigg|_{\bm \Pi = \hat{\bm \Pi}},
\]
taken with respect to the free parameters only (the initial state is excluded), and $\widehat{\bm V}=\widehat{\bm{\mathcal I}}^{-1}$ estimates $\operatorname{Var}(\hat{\bm\Pi})$. The Wald-type $100(1-\alpha)\%$ confidence interval for the $j$-th component is
\begin{equation}\label{eq:wald_CI}
  \Pi_j \in \Bigl[\hat\Pi_j \pm z_{1-\alpha/2}\sqrt{\widehat{V}_{jj}}\Bigr],
  \qquad j = 1,\dots,l,
\end{equation}
where $z_{1-\alpha/2}$ is the $(1-\alpha/2)$ quantile of the Normal distribution, and $l = |\bm\Pi|$. For parameters with bounded support, intervals are computed on a transformed scale and mapped back with the delta method, which enforces the constraint: a logarithmic scale for the variances $\sigma_i^2$ and the scales $\kappa_i$, and the inverse hyperbolic tangent scale for the autoregressive coefficients $f_i \in (-1,1)$.

\section{Package structure and usage} \label{sec:software}

\pkg{geossm} is a \proglang{Python} package (\proglang{Python} $\geq 3.10$, \code{pip install geossm}) whose modular structure mirrors the statistical workflow: data ingestion and validation, design-matrix construction, model specification and estimation. It consists of the submodules \code{geossm.datasets}, \code{geossm.covmodel}, \code{geossm.ssm} and \code{geossm.stmodel}, together with \code{geossm.data\_preparation}, as summarised in Table~\ref{tab:module}. Data preparation (Section~\ref{sec:designmatrices}), the generic linear-Gaussian state-space engine (Section~\ref{sec:ssm}) and the latent-process specifications (Section~\ref{sec:lrssm}) are fully decoupled and can be used independently. The numerical kernels are written in \pkg{JAX} \citep{bradbury2018jax}, which provides automatic differentiation, just-in-time (JIT) compilation and execution on CPU, GPU or TPU, while finite-element assembly uses \pkg{MFEM} \citep{andrej2024high} through its \pkg{PyMFEM} interface. We chose \proglang{Python} after comparing \proglang{R}, \proglang{Python} and \proglang{MATLAB} for computational statistics \citep{tedesco2025compR}. The package contains no device-specific code, and the active backend is selected by \pkg{JAX} at runtime (Section~\ref{sec:ssm}).

\begin{table}[t!]
\centering
\begin{tabular}{lp{10cm}}
\toprule
Module & Description \\
\midrule
\code{geossm.datasets} & Provides the bundled example datasets and their spatial domains, which are queried and loaded with \fct{list\_datasets} and \fct{load\_dataset} (Section~\ref{sec:datasets}). \\
\code{geossm.data\_preparation} & Validates long-format spatio-temporal data and turns a model formula into array-based design matrices, through \class{DesignMatricesBuilder} and \class{DesignMatrices} (Section~\ref{sec:designmatrices}). \\
\code{geossm.covmodel} & Implements the Stochastic Partial Differential Equation (SPDE) approximation \citep{lindgren2011explicit} to the Mat\'ern covariance function used by the low-rank model, through \class{SPDEApproxCov} and \class{FEMSolver}, and the mesh builders \fct{buildMesh2d} and \fct{buildMeshGrid2d} (Section~\ref{sec:covmodel}). \\
\code{geossm.ssm} & Implements the parts of the framework that are common to state-space model estimation, namely the Kalman filter, the smoother and the E-step sufficient statistics, through \class{StateSpaceModel} and \class{StateSpaceResults} (Section~\ref{sec:ssm}). \\
\code{geossm.stmodel} & Implements the low-rank spatio-temporal model of Eqs.~(\ref{eq:lrssm_eq})--(\ref{eq:lrssm_state}), with its EM estimation, inference and prediction, through \class{LRStateSpaceModel}, \class{FitOptions}, \class{ModelParams}, \class{LRStateSpaceResults} and \class{LRPredictionResults} (Section~\ref{sec:lrssm}). \\
\bottomrule
\end{tabular}
\caption{Submodules of the \pkg{geossm} package. The modules are decoupled and can be used independently.}
\label{tab:module}
\end{table}

The remainder of this section documents the main building blocks: bundled datasets (Section~\ref{sec:datasets}), design matrices (Section~\ref{sec:designmatrices}), the SPDE covariance (Section~\ref{sec:covmodel}), the state-space model (Section~\ref{sec:ssm}) and its low-rank extension (Section~\ref{sec:lrssm}). The main user-facing methods are summarised in Appendix~\ref{app:api}; the complete API reference is in the package documentation.

\subsection{Built-in datasets (module geossm.datasets)} \label{sec:datasets}
The \code{geossm.datasets} submodule provides spatio-temporal datasets. Datasets are stored as package data (parquet files for the data and shapefiles for the associated spatial support) and are queried and loaded through two functions, \fct{list\_datasets} and \fct{load\_dataset}, so that the user never has to know the on-disk layout of the package.

\fct{list\_datasets} returns a formatted table with, for every bundled dataset, its name, its type (\code{data} or \code{geometry}), the file extension, and the file size in megabytes; datasets larger than 10~MB are flagged with an asterisk. \code{load\_dataset(name, return\_geometry=True)} loads the requested dataset into a \class{geopandas.GeoDataFrame} \citep{jordahl2020geopandas} and, if \code{return\_geometry=True} (the default), also returns a second \class{geopandas.GeoDataFrame} describing the geographical domain (e.g., an administrative boundary). 

\begin{CodeChunk}
\begin{CodeInput}
import geossm.datasets as datasets

## list the datasets bundled with the package
print(datasets.list_datasets())
\end{CodeInput}
\begin{CodeOutput}
Dataset         Type       Ext     Size (MB)
--------------------------------------------
agrimonia       data       parquet     15.705 *
aqclim_points   data       parquet     25.007 *
agrimonia       geometry   shp         0.005
aqclim_points   geometry   shp         6.027
\end{CodeOutput}
\end{CodeChunk}

\begin{CodeChunk}
\begin{CodeInput}
## load the Agrimonia air-quality dataset (Fasso et al. 2023)
agrimonia_df, lombardy_shp = datasets.load_dataset("agrimonia")
\end{CodeInput}
\end{CodeChunk}

The datasets currently included in the \pkg{geossm} package are \emph{Agrimonia} \citep{fasso2023agrimonia} and the \emph{AQCLIM} dataset \citep{FustaMoro2026}. Both are open-source and ready-to-use datasets available from the Zenodo repository \citep{fassozenodo, FustaMorozenodo}, respectively. Agrimonia is a collection of daily livestock, climate (CL), and air-quality (AQ) measurements recorded at a set of monitoring stations in the Lombardy region (Italy, Po Valley) covering the years 2016--2021; the accompanying geometry is the administrative boundary of Lombardy. 
The AQCLIM dataset is a daily AQ and CL data product aiming at standardising access to Italian AQ and CL data. It is available from 2013 to 2023; for ease of distribution, the \pkg{geossm} package includes only the year 2023. The full dataset is, however, available open-source on the Zenodo repository \citep{FustaMorozenodo}.  

The data returned by \fct{load\_dataset} already carry the point geometry of the monitoring network and its coordinate reference system (CRS, here WGS~84 longitude/latitude), so they can be passed directly to the rest of the package, as shown in Section~\ref{sec:designmatrices}.

\subsection[Data format and design matrices (module geossm.data-preparation)]
{Data format and design matrices (module \texttt{geossm.data\_preparation})}
\label{sec:designmatrices}

\subsubsection{Input format}
\pkg{geossm} expects the observed spatio-temporal data as a single \class{geopandas.GeoDataFrame} in \emph{long} format, i.e., one row per site--time combination, with the following requirements:

\begin{itemize}
  \item a \code{geometry} column, populated with a single, homogeneous \pkg{shapely} geometry type, and a valid CRS. Each site that is not a point is represented by its centroid, with a warning;

  \item a \code{Time} column (or any other single column of \code{datetime64} type, which is auto-detected if no column is literally named \code{Time}) holding the temporal index, with regularly spaced timestamps;

  \item a complete site $\times$ time grid: every site has one row per timestamp, and an unobserved response is left as \code{NaN} rather than dropped, so that irregular reporting is treated as missing data by the Kalman filter;

  \item any number of numeric columns to be used as the response and/or covariates in the model formula.
\end{itemize}

Coordinates are used as they are, in the units of the data CRS: \pkg{geossm} does not re-project the data. The mesh, the SPDE operator and the range parameter are planar in those units, so a geographic CRS is accepted with a warning, and the data should be projected first (\code{geodf.to\_crs(\ldots)}) for metric distances. Appendix~\ref{app:data} collects the remaining data-handling rules.

\subsubsection{The DesignMatrices container}

Once validated, the long-format table is turned into a fixed, array-based representation via the \class{DesignMatricesBuilder} class. Given a Wilkinson-style model formula parsed with \pkg{patsy} (supporting arbitrary transformations of the response and covariates, e.g. \code{np.log(\ldots)} or \code{standardize(\ldots)}), the builder returns a \class{DesignMatrices} object that stores:

\begin{itemize}
  \item the response array \code{y}, of shape $N \times T$;
  \item the covariate array \code{X}, of shape $N \times b \times T$;
\end{itemize}

where $b$ is the number of columns in the design matrix implied by the right-hand side of the formula (including the intercept, if present). This $[N \times b \times T]$ layout is used consistently across the package: it is the array shape expected by \class{StateSpaceModel} (Section~\ref{sec:ssm}) for the exogenous covariates \code{Xbeta}, and it is what makes the state-space recursions
vectorizable, and hence \pkg{JAX}-compilable, over both sites and time. Once built, the same builder evaluates new data with \fct{build\_predict}, reusing the training state of the formula (e.g. the mean and standard deviation of \code{standardize(\ldots)}), so that covariates are transformed consistently between training and prediction. A formatted summary of the resulting arrays is available through \fct{summary} in the style of \pkg{statsmodels} \citep{seabold2010statsmodels}. An example to create the design matrix starting from the Agrimonia dataset is as follows:  

\begin{CodeChunk}
\begin{CodeInput}
from geossm import DesignMatricesBuilder
import geossm.datasets as datasets

## load the Agrimonia dataset (already a GeoDataFrame)
agri, shape = datasets.load_dataset("agrimonia")

## project to metres (EPSG:32632)
agri = agri.to_crs(epsg=32632)
shape = shape.to_crs(epsg=32632)

## build the design matrices from a Wilkinson-style formula
builder = DesignMatricesBuilder(
  agri, "np.sqrt(AQ_pm10) ~ 1 + WE_temp_2m", verbose = True)

df = builder.build()

## inspect the resulting object
print(df.shape)      # (N, b, T)
print(df.summary())  # formatted, statsmodels-style summary
\end{CodeInput}
\end{CodeChunk}

Besides \code{X} and \code{y}, the \class{DesignMatrices} object retains the metadata required to interpret the array representation: the site coordinates, the CRS, the time index and its sampling interval, the parsed formula, and a summary of missingness in \code{y}; the full list of attributes is in the package documentation.

\subsection{Covariance model: the SPDE approximation of the Mat\'ern field (module geossm.covmodel)} \label{sec:covmodel}
 
To build the low-rank representation of the Mat\'ern covariance function and compute the sparse precision matrix of a GMRF obtained from the SPDE approach \citep{lindgren2011explicit}, the \code{geossm.covmodel} submodule provides two classes: \class{FEMSolver}, which wraps the finite element machinery, and \class{SPDEApproxCov}, which exposes the resulting GMRF as a Mat\'ern covariance model.

The class \class{FEMSolver} performs the finite-element assembly on a \code{meshio.Mesh} object, using an order-1 $\mathcal{H}^1$ finite element space in \pkg{PyMFEM}. As in \citet{lindgren2011explicit}, the diagonal \emph{mass} matrix $\bm C$ and the \emph{stiffness} matrix $\bm G$ are created from the linear and bilinear forms
\begin{equation}
\bm{C}_{ii}= \langle\psi_i,1 \rangle,
\qquad
\bm{G}_{ij}= \langle\nabla\psi_i,\nabla\psi_j\rangle.
\label{eq:bilinear_form}
\end{equation}
where $\{\psi_i\}_{i=1}^{R}$ are the basis functions of the finite element space. 

\class{FEMSolver} also classifies mesh vertices as \emph{inner} (inside the domain of interest) or \emph{outer} (in the surrounding buffer). The inner vertices define the latent state, while the outer vertices are integrated out by marginalisation \citep{rodeschini2026multivariate}. The FEM matrices are always assembled on the raw mesh coordinates with a planar metric, so the mesh, $\kappa$ and the range are in the units of the data CRS (Section~\ref{sec:designmatrices}). The \code{latlon} argument affects only \fct{distance} and the methods inherited from \pkg{gstools}, not the precision matrix. Appendix~\ref{app:fem} gives further details on the FEM assembly and on the methods inherited from \pkg{gstools}.

\class{SPDEApproxCov} subclasses the \class{Matern} covariance model of \pkg{gstools}. It implements the case $\nu = 1$ ($\alpha = 2$ in two dimensions) with unit marginal variance, so the constructor accepts only \code{nu=1} and \code{var=1}: the scale of the latent term is carried by the loadings $\bm W$, and the SPDE scale parameter $\kappa$ is the \code{rescale} argument. Once attached to a mesh via \code{.setup()}, \class{SPDEApproxCov} returns the sparse precision matrix through \code{.precision(rescale=None, marginal=False)}:
\begin{equation}
  \bm Q^{-1}(\kappa) \;=\; \sigma^2(\kappa)\, \bm K\, \bm C^{-1} \bm K, \qquad
  \bm K \;=\; \kappa^2 \bm C + \bm G, \qquad
  \sigma^2(\kappa) \;=\; \frac{1}{4\pi\kappa^2}, \label{eq:spde_approach}
\end{equation}
where $\sigma^2(\kappa)$ normalises the field to unit marginal variance; this is the matrix $\bm Q_i^{-1}(\kappa_i)$ that defines the innovation in Eq.~\eqref{eq:lrssm_state}. The practical range of the field, $\sqrt{8\nu}/\kappa$, is available as \code{.emp\_range}. Eq.~\eqref{eq:spde_approach} is defined on $\Omega \subset \mathbb{R}^2$ (extensions to general manifolds and linear networks are possible but not implemented in the current \pkg{geossm} release). The domain of scientific interest is passed to \code{.setup(mesh\_obj, domain=None)} as a \code{Polygon}, a \code{MultiPolygon} or a list of them, and it defaults to the convex hull of the mesh vertices.
 
\subsubsection{Mesh construction and quality control}
 
The topological mesh required by \class{FEMSolver} can either be supplied directly by the user (any \code{meshio.Mesh}) or generated with the \fct{buildMesh2d} utility of \code{geossm.covmodel}, which uses the \proglang{Python} API of \pkg{Gmsh} \citep{geuzaine2009gmsh} to build a 2D triangular mesh with a prescribed number of vertices in the domain of interest. Rather than requiring the user to tune edge lengths, as \code{inla.mesh.2d()} does in \pkg{R-INLA} \citep{blangiardo2013spatial}, \fct{buildMesh2d} takes the vertex budget directly: \code{lowrank} in $(0, 1]$ sets it to \code{round(lowrank * len(points))} vertices inside the domain, or \code{n\_vertices} gives it as an absolute number (which may exceed the number of observation locations). This is the mechanism that controls the rank $R$ of the latent field. 

\begin{figure}
    \centering
    \includegraphics[width=\linewidth]{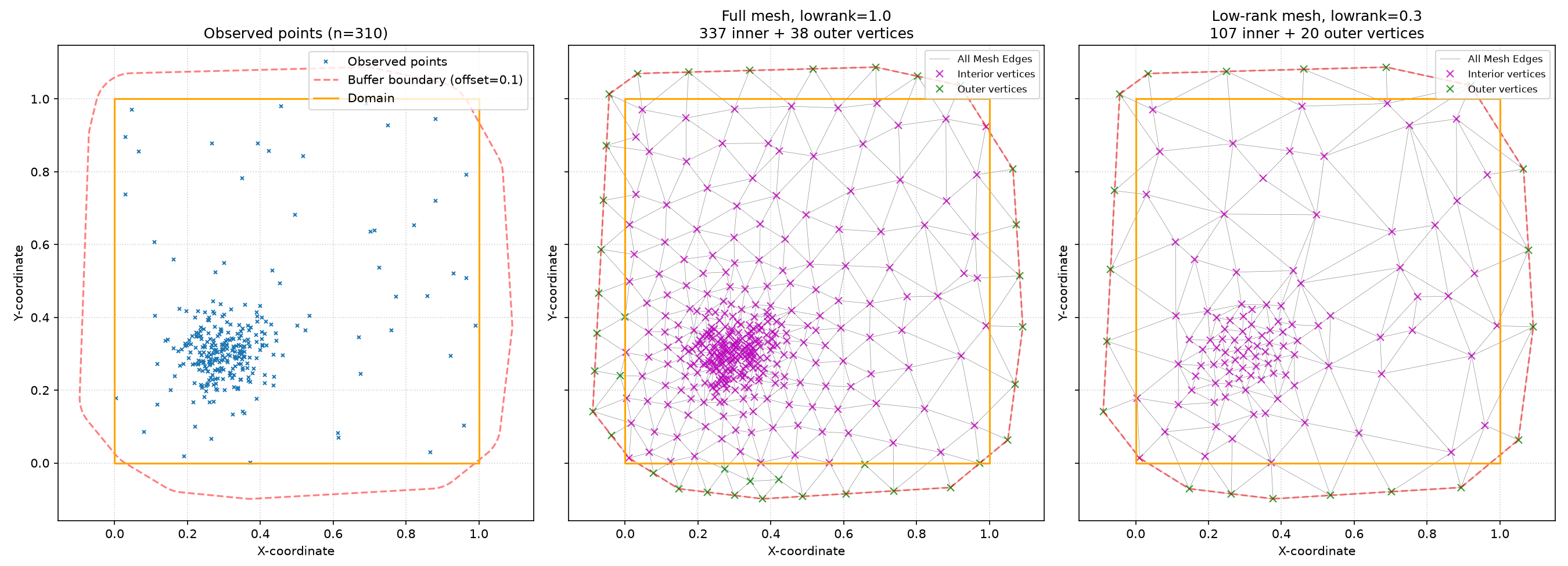}
    \caption{Example of meshes built with \fct{buildMesh2d} from 310 simulated, clustered observation locations that mimic heterogeneous sampling density. Left: observed points (blue crosses); centre: mesh with \code{lowrank=1} (337 inner vertices); right: mesh with \code{lowrank=0.3}. The orange and the red dotted line outlines mark the domain of interest and the buffered convex hull used for meshing, respectively. Replication code: \code{example\_mesh\_lowrank.py} in the package examples.}
    \label{fig:mesh_lowrank}
\end{figure}

The mesh is built over the convex hull of the \code{domain} (by default, the convex hull of \code{points}), extended outward by \code{offset}, and the local element size follows the intensity of \code{points}: finer where observations are dense, coarser where they are sparse. Figure~\ref{fig:mesh_lowrank} illustrates this for 310 simulated locations with one dense cluster and a sparse background. With \code{lowrank=1}, the mesh has 337 inner vertices, slightly more than the 310 observations because \fct{buildMesh2d} targets the requested budget while also satisfying geometric constraints on element shape; it is finest where the points are densest. With \code{lowrank=0.3}, the same domain is meshed with about 30\% of that budget. The parameter therefore controls the trade-off between the resolution of the latent field and the computational cost of the state-space recursions. 
Three further arguments tune the mesh. \code{eps} is the share of the budget spread uniformly over the domain, \code{gradation} bounds how fast the element size can change between neighbouring elements, and the optional \code{anchor\_spacing} places mesh vertices on a subset of the observation locations. Appendix~\ref{app:mesh} describes the algorithm.

\begin{CodeChunk}
\begin{CodeInput}
from geossm.covmodel import buildMesh2d, SPDEApproxCov
import numpy as np

## get the observed points and the domain
points = np.array([g.coords[0] for g in agri.geometry.unique()])
domain = [shape.geometry.iloc[0]]

## build a low-rank mesh
mesh_io, hull = buildMesh2d(points, lowrank=0.5,
        domain=domain, offset=3e4)

## attach the Matern/SPDE covariance model to the mesh
cov = SPDEApproxCov(latlon=False, rescale=1.5)
cov = cov.setup(mesh_io, domain=domain)

print(cov.summary())
invQ = cov.precision(marginal=True)
\end{CodeInput}
\end{CodeChunk}

The quality of the SPDE approximation, and hence of the estimated latent field, depends on the mesh design. First, the FEM approximation degrades on thin triangles, so the internal angles must stay bounded away from zero; \fct{buildMesh2d} warns if a soft target (\code{min\_angle}, $21^\circ$ by default) is not reached, and \class{FEMSolver} reports the \code{[min, mean, max]} of the internal angles and triangle areas. Second, the SPDE construction is exact only on an infinite domain: on a bounded mesh it implicitly imposes a Neumann boundary condition, which inflates the marginal variance near the mesh boundary. The meshed area is therefore made larger than the domain of interest, so that outer vertices absorb this boundary artefact. Both diagnostics, the angle/area statistics and the inner/outer vertex split, are reported by \code{.summary()}, so that a candidate mesh can be checked before estimation. Figure~\ref{fig:case_study_1_mesh} shows examples generated with \fct{buildMesh2d}.

\subsection{The state-space model (module geossm.ssm)} \label{sec:ssm}

The core of the \pkg{geossm} package is the \class{StateSpaceModel} class, a linear Gaussian state-space model with time-invariant system matrices,
\begin{align}
  \bm y_t &= \bm X_t \bm\beta + \bm H \bm z_t + \bm e_t, & \bm e_t &\sim \mathcal{N}(\bm 0, \bm R), \label{eq:obs}\\
  \bm z_t &= \bm F \bm z_{t-1} + \bm\eta_t, & \bm\eta_t &\sim \mathcal{N}(\bm 0, \bm Q), \label{eq:state}\\
  \bm z_0 &\sim \mathcal{N}(\bm \mu_0, \bm\Sigma_0), \label{eq:init}
\end{align}
with $\bm y_t \in \mathbb{R}^p$ and $\bm z_t \in \mathbb{R}^q$; $\bm R$ and $\bm F$ are diagonal. In this subsection, $p$ and $q$ denote the stacked observation and state dimensions, $\bm Q$ is the covariance of the state innovation, and $\bm z_t$ is the state (\code{x\_t} in the source code).

The class constructor mirrors Eqs.~(\ref{eq:obs})--(\ref{eq:init}), \code{StateSpaceModel(H, R, F, Q, x0, Sigma0, Xbeta, beta, xbeta\_names, backend, dtype)}, with the system matrices passed as arrays; missing arguments receive sensible defaults (zero mean and identity covariance for the initial state), so a \class{StateSpaceModel} can be initialised partially and completed later through \code{.set(\ldots)}. Matrix dimensions are checked before any numerical computation.

Given $\{\bm y_t\}_{t=1}^T$, the class implements the standard Kalman filter and the fixed-interval (Rauch--Tung--Striebel) smoother associated with model~(\ref{eq:obs})--(\ref{eq:init}). Three public methods expose them: \code{.filter(y\_t, \ldots)} runs the forward recursion and returns the filtered state $\hat{\bm z}_{t|t}$, its covariance $\bm P_{t|t}$, the one-step-ahead predictions $\hat{\bm z}_{t|t-1}$ and $\bm P_{t|t-1}$, the Kalman gain and the Gaussian log-likelihood $\ell(\bm y_1,\ldots, \bm y_T)$;  \code{.smoother(y\_t, \ldots)} adds the backward recursion and returns the smoothed state $\hat{\bm z}_{t|T}$, its covariance $\bm P_{t|T}$ and the lag-one covariance $\bm P_{t,t-1|T}$; \code{.estimate(y\_t, \ldots)} is an alias for \code{.smoother()}. The returned \class{StateSpaceResults} also provides the second moments $\bm S_{11} = \sum_t \mathbb{E}[\bm z_t \bm z_t^\top \mid \bm y_{1:T}]$, $\bm S_{10} = \sum_t \mathbb{E}[\bm z_t \bm z_{t-1}^\top \mid \bm y_{1:T}]$ and $\bm S_{00} = \sum_t \mathbb{E}[\bm z_{t-1} \bm z_{t-1}^\top \mid \bm y_{1:T}]$ through \code{.compute\_expected\_values()}; these are the sufficient statistics of the EM M-step \citep{shumway2000time}.

\begin{figure}
    \centering
    \includegraphics[width=\linewidth]{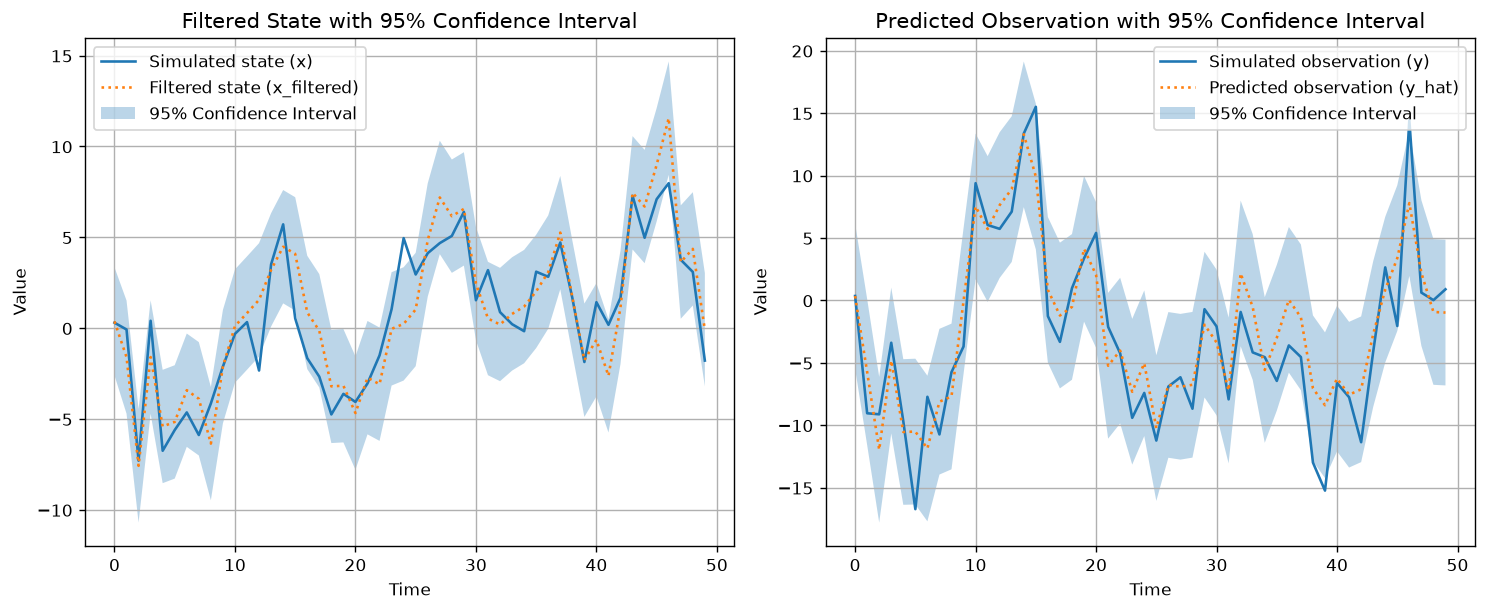}
    \caption{
    Filtering synthetic data with \code{.filter()}: the filtered state and its 95\% confidence interval (left), and the predicted $\hat{\bm y}_t$ and its 95\% confidence interval (right). Solid lines show the truth and dotted lines the estimates. Empirical coverage is 0.92 for $\hat{\bm z}_t$ and 0.97 for $\hat{\bm y}_t$.
    }
    \label{fig:coverage_probability}
\end{figure}

All three methods return a \class{StateSpaceResults} object that additionally computes residual diagnostics and confidence intervals for the state. Predictions $\hat{\bm y}_t$ can be obtained from a filtered or smoothed state with \code{.predict(H, x\_T, P\_T, Xbeta, beta)}. Intervals for the fitted values $\hat{\bm y}_t$ and their coverage probabilities require the predictive covariance $\bm \Sigma_{\hat{\bm y}_t}$ (\code{Sigma\_y\_hat}), which \fct{predict} computes from the state covariances $\bm P_{t|T}$; both are plug-in quantities. A synthetic dataset can be generated with \code{.sim(seed, \ldots)}. Figure~\ref{fig:coverage_probability} shows the filtered state $\hat{\bm z}_t$ and the predicted observation $\hat{\bm y}_t$ with their 95\% confidence intervals. A local-level model ($p=q=1$, $F=1$, i.e., a random walk) is created as follows:

\begin{CodeChunk}
\begin{CodeInput}
import jax.numpy as jnp
from geossm.ssm import StateSpaceModel as ssm

## a local-level model, T = 200
model = ssm(
  H = jnp.eye(1), R = jnp.array([[0.5]]),
  F = jnp.eye(1), Q = jnp.array([[0.1]]),
  Xbeta = jnp.zeros((1, 1, 200))
)

## simulate, then filter/smooth the simulated series
y_t, z_t, stats, tdelta = model.sim(seed = 123)
res = model.smoother(y_t)

print(res.llf)             # Gaussian log-likelihood
print(model.summary())     # statsmodels-style model summary
\end{CodeInput}
\end{CodeChunk}

\subsubsection{Computational backend}\label{sec:ssm:backend}

\begin{figure}
    \centering
    \includegraphics[width=\linewidth]{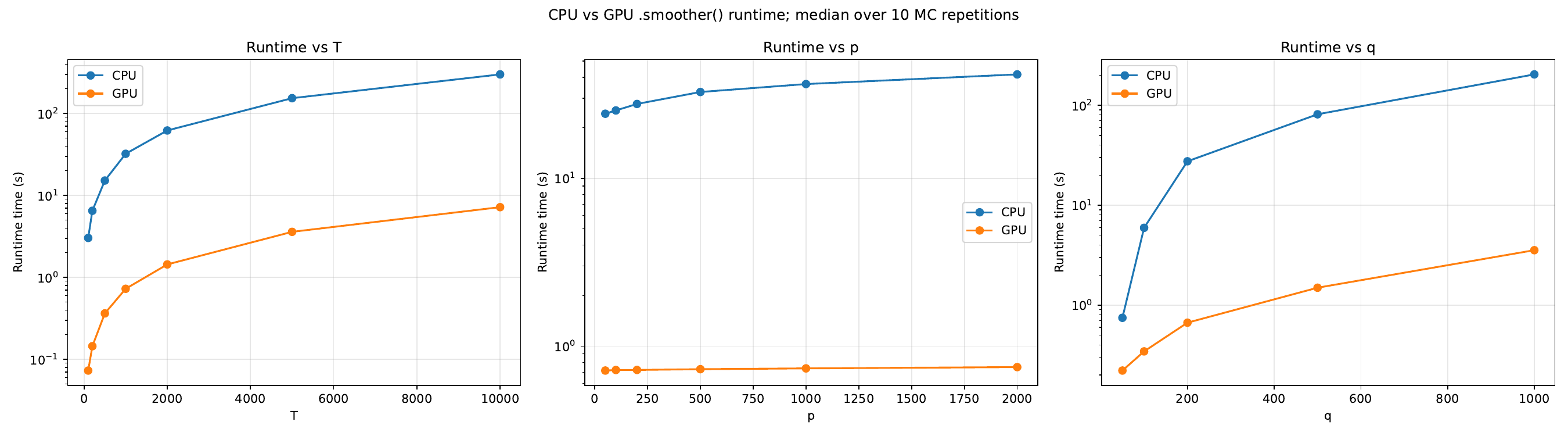}
    \caption{
    Wall-clock runtime (in seconds) of \code{.smoother()} on the CPU and GPU backends versus time-series length $T$, observation dimension $p$ and state dimension $q$; each point is the median over 10 simulations per setting. The GPU and CPU benchmarking is available through the bundled package examples at \url{examples/benchmark_SSM_GPU.py}. The computation time refers to a machine with an AMD EPYC 7302 with a total of 32 cores and equipped with an Nvidia Blackwell GPU with 96GB of memory.
    }
    \label{fig:gpu_cpu_filter}
\end{figure}

Every numerical computation of \class{StateSpaceModel} -- the Kalman filter, the smoother, the E-step second moments and the prediction step -- is implemented in \code{jax.numpy} and wrapped with \code{jax.jit}, and the time recursion is expressed with \code{jax.lax.scan} rather than a \proglang{Python} \code{for} loop. This has two consequences. First, the recursions are compiled once (per input shape and dtype) into an XLA computation graph and dispatched to whichever accelerator \pkg{JAX} detects -- CPU, GPU or TPU -- without changes to \pkg{geossm}; the device can be selected explicitly with \code{backend = "cpu"} or \code{backend = "gpu"} (or a \code{jax.Device}), while \code{"auto"} (the default) delegates the choice to \pkg{JAX}. Second, because the loop is expressed with \code{jax.lax.scan}, the compiled recursion does not grow with $T$, which keeps compilation time and memory footprint low for long time series. The only kernel that is \emph{not} JIT-compiled is \code{.sim()}: its state-transition loop is a plain \proglang{Python} \code{for} loop over \code{jax.numpy} operations, which still runs on the active device but without ahead-of-time compilation. Table~\ref{tab:api} summarises the main methods; the filtering, smoothing, prediction and E-step kernels are JIT-compiled, while \code{.sim()} is not. Some \pkg{JAX} settings, such as GPU memory allocation and the persistent compilation cache, are process-wide: \pkg{geossm} never changes them, and Appendix~\ref{app:jax} lists the relevant ones.
Figure~\ref{fig:gpu_cpu_filter} compares \code{.smoother()} on CPU and GPU backends as a function of the series length $T$, the observation dimension $p$ and the state dimension $q$, computing the median over 10 simulations per setting. 

\subsubsection{Floating-point precision}

The \class{StateSpaceModel} class supports \code{float32} and \code{float64} arithmetic on CPU and GPU. The default \code{dtype=jnp.float32} is faster and more memory-efficient. Because 64-bit mode is a process-wide \pkg{JAX} setting, \code{dtype=jnp.float64} requires \code{jax.config.update("jax\_enable\_x64", True)} before any array is created; otherwise a \code{ValueError} is raised.


\FloatBarrier

\subsection{The low-rank state-space model (module geossm.stmodel)} \label{sec:lrssm}

The \class{LRStateSpaceModel} class extends \class{StateSpaceModel}. Following \citet{rodeschini2026multivariate}, it represents one or more latent Gaussian processes as \emph{low-rank} GMRFs obtained from a finite-element (FEM) discretisation of the SPDE representation of the Mat\'ern covariance function \citep{lindgren2011explicit}. Concretely, the observation matrix $\bm H$ in Eq.~(\ref{eq:obs}) is replaced by the block matrix
\begin{equation}
  \bm H = \bigl[\, W_{ij}\, \bm \Phi_{ij} \,\bigr]_{ij}, \qquad q \ll p,
\end{equation}
where $\bm \Phi_{ij}$ collects the FEM basis functions of latent component $j$ evaluated at the observation sites of variable $i$, so each variable can have its own sites. The state-innovation covariance $\bm Q$ is built directly from the sparse precision matrix of Section~\ref{sec:covmodel}, rather than from a dense pointwise covariance, with one block per latent component. The bases are normalised so that each row sums to one. A site with an empty basis row, or outside the latent domains, is \emph{outside the support} of the latent field: it is reported with a warning, flagged in \code{.in\_support}, and treated as missing in the fit.

\class{LRStateSpaceModel} is built directly from a \class{geopandas.GeoDataFrame} (as in Section~\ref{sec:designmatrices}), one model formula per response variable, allowing for multivariate observations, and one spatial domain per formula. As in \pkg{patsy}, a formula includes an intercept unless it is removed; a response name alone, such as \code{"AQ\_pm10"}, means \code{"AQ\_pm10 ~ 1"}. Internally, the constructor calls \class{DesignMatricesBuilder} once per formula, keeping only the sites inside the corresponding domain, and stacks the resulting arrays into a single, block-structured observation vector. This measurement domain is distinct from the latent domain of each component, which is fixed by \code{SPDEApproxCov.setup()}. Then \code{.setup(cov\_fun)} attaches a list of already set up \class{SPDEApproxCov} objects, one per latent component.

Finally, \code{.fit(params0, options)} estimates the parameters of Section~\ref{sec:lrssm_model} by the EM algorithm: $\bm \beta$ (\code{beta}), $\bm \sigma^2$ (\code{s2e}), $\bm f$ (\code{f}, the autoregressive coefficients), $\bm W$ (\code{A}) and $\kappa_1, \dots, \kappa_q$ (\code{ks}). The algorithm alternates an E-step, inherited from the JIT-compiled Kalman filter and smoother of Section~\ref{sec:ssm}, with a conditional M-step in which each update uses the latest values of the others. All updates are in closed form except for $\kappa_i$, which is found by L-BFGS-B (\code{scipy.optimize.minimize}) over $\log\kappa_i$ with exact \pkg{JAX} gradients; derivations are in \citet{rodeschini2026multivariate}.

Given the smoothed moments $\bm S_{i,10}$ and $\bm S_{i,00}$ of the $i$ latent process, the M-step for $f_i$ admits two updates:
\begin{equation}
  \hat {f}_{i,W}=\frac{\operatorname{tr}\{\bm Q_i^{-1}(\kappa_i)\bm S_{i,10}\}}{\operatorname{tr}\{\bm Q_i^{-1}(\kappa_i)\bm S_{i,00}\}},
  \qquad
  \hat {f}_{i,U}=\frac{\operatorname{tr}(\bm S_{i,10})}{\operatorname{tr}(\bm S_{i,00})}.
  \label{eq:f-updates}
\end{equation}
The weighted update $\hat {f}_{i,W}$ maximises the expected complete-data log-likelihood, so the resulting algorithm is a proper EM algorithm that converges to a stationary point of the likelihood. Both updates solve the unbiased equation $\operatorname{tr}\{\bm M(\bm S_{i,10}-f_i \bm S_{i,00})\}=0$ and are consistent under the model, with $\bm M=\bm Q_i^{-1}(\kappa_i)$ the efficient choice. The weighted update gives equal weight to all spatial modes; the unweighted update $\hat f_U$ weights each mode by its variance, measures the persistence of the regional large-scale component and performs better when the model is misspecified. The unweighted estimate has been used extensively in environmental applications \citep{finazzi2015d, FinazziDSTEMv2}, and is the default in \pkg{geossm} (\code{f\_update="unweighted"}); however, it is not the exact MLE and the confidence intervals are approximate. 
As in the parent class, \class{LRStateSpaceModel} supports \code{float32} and \code{float64}. Initial values are data-driven unless supplied in \code{params0}, a \class{ModelParams} dataclass of individually fixable \class{Param} objects (registered as a \pkg{JAX} pytree), so any subset of parameters can be held fixed, e.g., for identifiability or sensitivity analysis. The stopping rule is set by the immutable \class{FitOptions} dataclass: estimation stops after \code{max\_iter} iterations or when the change in log-likelihood per observed value, $|\ell_k - \ell_{k-1}| / n_{\text{obs}}$, falls below \code{tol\_relat}. 

\begin{CodeChunk}
\begin{CodeInput}
from geossm.stmodel import LRStateSpaceModel, FitOptions

## extract the domain
domain = [shape.geometry.iloc[0]]

## Create the LR-SSM object
model = LRStateSpaceModel(
  agri, ["AQ_pm10 ~ 1 + WE_temp_2m"], 
  domain = domain, 
  verbose = True)

## attach the Matern-SPDE covariance 
model = model.setup(cov_fun = [cov])

## estimate the model by EM
opt = FitOptions(max_iter = 50)
results = model.fit(options = opt)
print(results.summary())
\end{CodeInput}
\end{CodeChunk}

The fit returns an \class{LRStateSpaceResults} object. The diagnostics of Section~\ref{sec:model_validation} are available directly: Eqs.~\eqref{eq:rmse_global}--\eqref{eq:rmse_temporal} are computed by \code{results.rmse(which="global")} (or \code{"space"} and \code{"time"}) on the in-sample smoothed fit, while Eqs.~\eqref{eq:aic} and \eqref{eq:bic} are exposed as \code{results.aic} and \code{results.bic}. Standard errors are not computed by default, because the Hessian of Section~\ref{sec:vcov} is demanding in time and memory for large models: after \code{results.compute\_cov\_params()}, the attributes \code{results.bse} and \code{results.pvalues}, the method \code{results.conf\_int()} and the summary \code{results.summary()} report them.

Once fitted, \code{results.predict(df)} maps the estimated latent field onto a (possibly new) set of locations at time points of the fitted period and returns the predicted mean and point-wise variance as arrays; \code{model.predict(df, results)} is a shortcut. \code{results.get\_prediction(df)} returns an \class{LRPredictionResults} object with the predictive covariance, the back-transformation to the original scale (\fct{back\_transform}), the export to a \class{geopandas.GeoDataFrame} (\fct{to\_geo}) and the change of support to polygons (\fct{to\_poly}), described in Appendix~\ref{app:back_transformation}. \code{.sim(formulas, seed, params)} generates synthetic multivariate spatio-temporal data from a user-specified low-rank model, useful for simulation studies. As with \class{StateSpaceModel}, the filtering, smoothing and prediction steps are \code{jax.jit}-compiled and therefore GPU/TPU-accelerated, as are the closed-form M-step updates and the gradient of the $\kappa_i$ objective.

\section{Case study 1: Univariate modelling of PM$_{10}$ over Italy}
\label{sec:casestudy1}

The first case study maps daily concentrations of coarse particulate matter ($\mathrm{PM}_{10}$) over Italy in 2023, measured at $n_1 = 491$ ground-level monitoring stations irregularly distributed over the country (490 inside the spatial domain used below), with $T = 365$ days. We model the log-concentration as a function of standardised 2\,m temperature $x_{t2m}(\bm s,t)$, wind speed $x_{ws}(\bm s, t)$ and relative humidity $x_{rh}(\bm s, t)$:
\begin{equation}
    \log y_{\mathrm{PM}_{10}}(\bm s, t) = \beta_0 + x_{t2m}(\bm s,t) \beta_1 + x_{ws}(\bm s, t) \beta_2 + x_{rh}(\bm s, t) \beta_3 + \bm W \bm \Psi_R(\bm s) \bm z(\mathcal{V}_R,t) + \epsilon(\bm s, t),
    \label{eq:pm_10_univariate}
\end{equation}
where $\beta_j$, $j = 0, \dots, 3$, are the regression coefficients to be estimated and $\bm z(\mathcal{V}_R,t)$ is the low-rank spatio-temporal latent variable estimated by the Kalman filter and smoother. Since Eq.~\eqref{eq:pm_10_univariate} is univariate, $\bm W$ is a $1 \times 1$ matrix and $\bm z(\mathcal{V}_R,t)$ is an $R \times 1$ vector, with $R$ the rank of the low-rank approximation (Section~\ref{sec:lrssm}).

The dataset is bundled with \pkg{geossm} and can be loaded directly with
\fct{load\_dataset}. The Italian boundary is distributed as a set of lines, so we first turn the three longest ones into polygons (the mainland, Sicily and Sardinia):
\begin{CodeChunk}
\begin{CodeInput}
import numpy as np
import jax
import jax.numpy as jnp
from shapely import ops
from shapely.ops import polygonize
from shapely.geometry import MultiLineString, MultiPolygon
import geossm.datasets as df
from geossm.covmodel import SPDEApproxCov as matern_spde, buildMesh2d
from geossm.stmodel import LRStateSpaceModel as lrssm, FitOptions

jax.config.update("jax_enable_x64", True)  # needed for dtype=jnp.float64

grins, shape = df.load_dataset("aqclim_points")

## Project the dataset and the shape into metric coordinates
grins = grins.to_crs(epsg=32632)
shape = shape.to_crs(epsg=32632)

shape["geometry"] = shape.geometry.apply(
    lambda geom: MultiLineString(
        sorted(geom.geoms, key=lambda g: g.length, reverse=True)[:3]
    )
    if geom.geom_type == "MultiLineString"
    else geom
)

italy_union = ops.unary_union(shape.geometry)
polygons = list(polygonize(italy_union))

## stations measuring PM10
st = grins.loc[grins["AQ_mean_PM10"].notna(), "AirQualityStation"].unique()
gdfpm10_train = grins[grins["AirQualityStation"].isin(st)].copy()

## Set extreme values to missing
q001, q999 = gdfpm10_train["AQ_mean_PM10"].quantile([0.001, 0.999])
inx = ~gdfpm10_train["AQ_mean_PM10"].between(q001, q999)
gdfpm10_train.loc[inx, "AQ_mean_PM10"] = np.nan
\end{CodeInput}
\end{CodeChunk}
This returns the \class{GeoDataFrame} \code{gdfpm10\_train}, containing the $\mathrm{PM}_{10}$ observations together with the covariates and station coordinates for all 491 monitoring stations over the 365 days of 2023, and the polygons \code{domain} defining the spatial domain $\mathcal{D} \subset \mathbb{R}^2$ of the model.

\subsection{Mesh construction and the SPDE-based covariance}

\begin{figure}
    \centering
    \includegraphics[width=\linewidth]{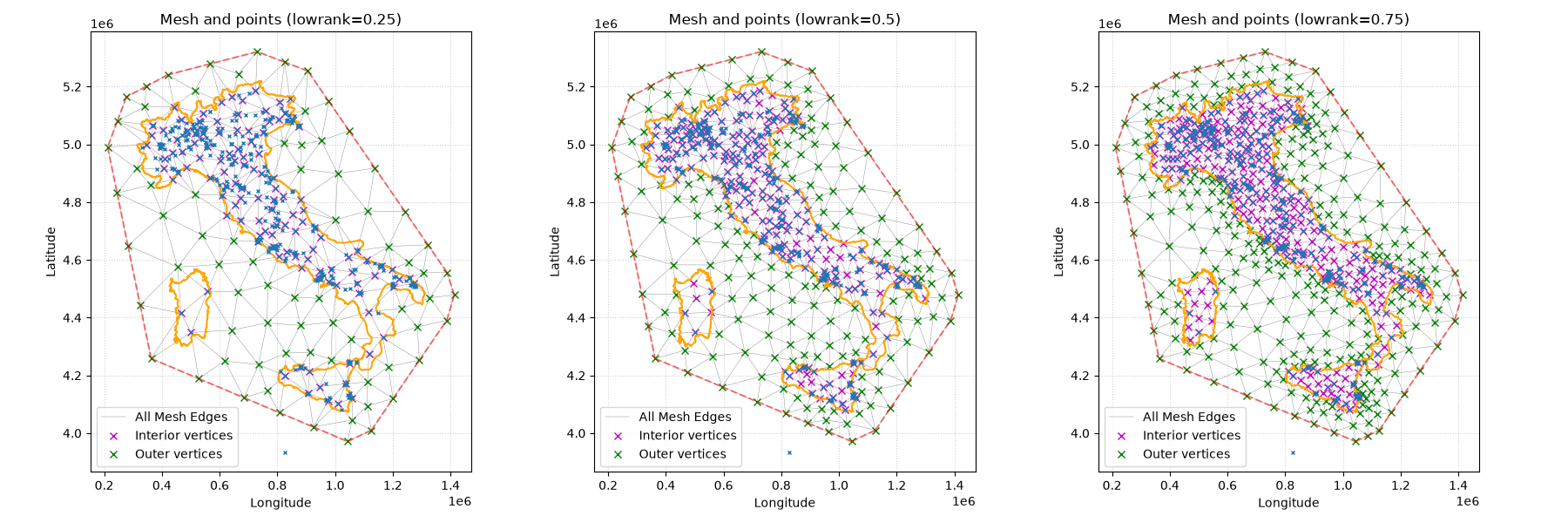}
    \caption{Low-rank meshes (pink crosses) for a Mat\'ern covariance over Italy (orange solid line) with \code{lowrank} $=0.25,0.50,0.75$ (columns) and \code{gradation=0.5}. Outer mesh vertices are green, the extended boundary (see \code{offset}) is the dotted red line, and the observed points are blue dots.}
    \label{fig:case_study_1_mesh}
\end{figure}

The low-rank latent field $\bm z(\mathcal{V}_R,t)$ is built from an FEM discretisation of the SPDE representation of a Mat\'ern covariance (Section~\ref{sec:covmodel}), which requires a triangular mesh $\mathcal{V}_R$ covering the spatial domain. The mesh is constructed once, in a backend-agnostic way, with \fct{buildMesh2d}, and it is shared by all the fits below:

\begin{CodeChunk}
\begin{CodeInput}
points = np.array([g.coords[0] for g in gdfpm10_train.geometry.unique()])

lowrank = [0.25, 0.5, 0.75]
cov_funcs = []
for lr in lowrank:

    # Create the mesh
    mesh_io, poly = buildMesh2d(points, lowrank = lr, domain=polygons, 
        offset=1e4,eps=0.1, gradation=0.5, anchor_spacing=0.3,
        min_angle=10, return_info=False)

    # Matérn SPDE covariance on the mesh (initial values: nu=1, var=1)
    cov_fun = matern_spde(latlon=False, nu=1, var=1, rescale=3e-5)
    cov_fun = cov_fun.setup(mesh_io, domain=polygons)
    cov_funcs.append(cov_fun)
\end{CodeInput}
\end{CodeChunk}

where \code{points} are the coordinates of the 491 monitoring stations. The \code{lowrank} argument is the key control on the dimensionality of the latent process: it sets the number of mesh vertices inside the domain, and hence the rank $R$ of $\bm z(\mathcal{V}_R,t)$, to approximately \code{round(lowrank * len(points))}. The mesh is finer where stations are dense, according to a kernel estimate of their intensity with bandwidth \code{bandwidth} (defaulting to Scott's rule, in the units of the coordinates); \code{eps} spreads 10\% of the budget uniformly over Italy, \code{gradation} limits the change in element size between neighbouring elements, and \code{anchor\_spacing} makes a subset of the stations mesh vertices (Appendix~\ref{app:mesh}). Figure~\ref{fig:case_study_1_mesh} shows the meshes generated with \code{lowrank} $\in\{0.25,0.50,0.75\}$ and \code{gradation=0.5}; smaller values of \code{gradation} give smoother transitions and, in the buffer, more outer vertices for the same rank $R$.

Setting \code{lowrank=0.75} targets $R = 368$, i.e., approximately 75\% of the monitoring stations; with the settings above, the mesh has $R = 371$ inner and 199 outer vertices. Its smallest internal angle is about $14.6^\circ$. The argument \code{lowrank} is the tuning parameter varied in the timing/accuracy comparison of Section~\ref{sec:results1}. Given the mesh, \fct{setup} instantiates and attaches the Mat\'ern covariance used in estimation.

Here \code{nu=1} and \code{var=1} are the only values supported by \class{SPDEApproxCov}.
Since the coordinates are in metres, the mesh, $\kappa$ and the range are also in metres. Internally, \class{SPDEApproxCov} assembles $\bm C$ and $\bm G$ by Eq.~\eqref{eq:bilinear_form} on \code{mesh\_io} and forms the precision matrix $\bm Q^{-1}(\kappa)$ that parametrises the prior on $\bm z(\mathcal{V}_R,t)$; \code{domain} only flags which mesh vertices are \emph{inner}, and these are exactly $\mathcal{V}_R$, so $R$ equals their count.

\subsection{Model specification and estimation}
\label{sec:results1}

The fixed-effects part of Eq.~\eqref{eq:pm_10_univariate} is declared through a \pkg{patsy}-style formula string and passed, together with the data and the spatial domain, to the \class{LRStateSpaceModel} constructor:
\begin{CodeChunk}
\begin{CodeInput}
formula = ("np.log(AQ_mean_PM10) ~ 1 + standardize(CL_t2m)"
    " + standardize(CL_windspeed) + standardize(CL_rh)")

backends = ["cpu", "gpu"]

# Set the options for the fitting procedure
opt = FitOptions(max_iter=50, tol_relat=1e-4, verbose=False)

for cov_fun, lr in zip(cov_funcs, lowrank):
    for backend in backends:

        # from a list of polygons to a multi-polygon
        union = ops.unary_union(polygons)
        
        # Create the model
        model = lrssm(
            df=gdfpm10_train,
            formulas=[formula],
            domain=[union],
            verbose=False, backend=backend, dtype=jnp.float32)


        # Set up the model cov.
        model = model.setup(cov_fun=[cov_fun])
        
        # Fit the model using the EM algorithm with the specified options
        results = model.fit(options=opt)

\end{CodeInput}
\end{CodeChunk}

The constructor parses the formula into the design matrix of the fixed effects of Eq.~\eqref{eq:pm_10_univariate} and validates that the spatial domain matches the number of formulas (one formula/domain pair per response variable, here just $\mathrm{PM}_{10}$, consistent with the univariate model). We drop stations outside the domain at this stage, leaving 490 sites. \fct{setup} then attaches the pre-built covariance function \code{cov\_func} to the single latent component $\bm z(\mathcal{V}_R,t)$. The \code{backend} argument (\code{"cpu"} or \code{"gpu"}) selects the \proglang{JAX} device used to run the Kalman filter, smoother, and E-step routines (Section~\ref{sec:ssm}) and \code{dtype=jnp.float32} fixes the single-precision arithmetic throughout the EM recursion. The model is estimated by maximum likelihood via the EM algorithm (see \cite{rodeschini2026multivariate}) and run with \fct{fit}. Optionally, a \class{FitOptions} object can be passed to the fit function: 
\begin{CodeChunk}
\begin{CodeInput}
opt = FitOptions(max_iter=50, tol_relat=1e-4, verbose=True)
rs = model.fit(options=opt)
\end{CodeInput}
\end{CodeChunk}

where \code{max\_iter} caps the number of EM iterations and \code{tol\_relat} is the tolerance on the change in log-likelihood per observed value used as the convergence criterion, as detailed in Section~\ref{sec:lrssm}. \fct{fit} returns a results object exposing, among others, \code{results.mse()}, \code{results.llf}, \code{results.params} and the cumulative per-iteration runtimes \code{results.runtime\_tot\_estep} and \code{results.runtime\_tot\_mstep}, which we use below to compare estimation cost and accuracy across ranks $R$.

For each rank, the same mesh and covariance function are used on both backends. Table~\ref{tab:ex1_timing} reports the first run, which includes JIT compilation, and a warm run that reuses the compiled kernels. The GPU is up to 44 times faster than the CPU, and on the GPU compilation dominates the first fit; enabling the persistent compilation cache (Appendix~\ref{app:jax}) avoids this cost in later sessions when the array shapes are unchanged.

The complete case study is available with the package documentation, both as a \proglang{Python} script (\code{case_studies/LRSSM_grins_PM10_benchmark.py}) and as a \proglang{Jupyter} notebook. To run it on a CPU-only machine, set \code{backend = "cpu"} (instead of \code{backend = "gpu"}) when constructing the model.

\begin{table}[t!]
\centering
\begin{tabular}{rrrrrrrrrr}
\toprule
 & & \multicolumn{3}{c}{First run (s)} & \multicolumn{3}{c}{Warm run (s)} & & \\
\cmidrule(lr){3-5} \cmidrule(lr){6-8}
\code{lowrank} & $R$ & CPU & GPU & Speed-up & CPU & GPU & Speed-up & MSE & Log-lik. \\
\midrule
0.25 & 124 &  171.7 & 37.5 &  4.6$\times$ &  158.7 &  9.2 & 17.2$\times$ & 0.08 & $-50718.1$ \\
0.50 & 250 &  640.2 & 47.7 & 13.4$\times$ &  650.5 & 17.7 & 36.8$\times$ & 0.06 & $-41134.7$ \\
0.75 & 371 & 1217.1 & 74.1 & 16.4$\times$ & 1234.0 & 27.9 & 44.2$\times$ & 0.05 & $-38642.5$ \\
\bottomrule
\end{tabular}
\caption{Total EM estimation time (E-step plus M-step) of the univariate LR-SSM
on the CPU and GPU backends for three values of \code{lowrank}, where $R$ is the
number of inner mesh vertices. The first run includes JIT compilation of the
kernels; the warm run reuses the compiled kernels. Speed-up is the ratio of CPU
to GPU time. MSE and log-likelihood are on the log scale; the values shown are
from the CPU backend, and the GPU values differ by at most 1.1 in the
log-likelihood because of single-precision arithmetic. Hardware and software
versions are listed in Appendix~\ref{app:env}.}
\label{tab:ex1_timing}
\end{table}

\FloatBarrier

\section{Case study 2: Multivariate modelling of PM concentrations}
\label{sec:case_study_2}

We jointly model $\mathrm{PM}_{10}$ and $\mathrm{PM}_{2.5}$ over Lombardy with the built-in Agrimonia dataset \citep{fasso2023agrimonia} for 2019--2020 ($T = 731$ days). The two pollutants share sources and meteorological drivers, so a bivariate model borrows strength across them; this matters because the $\mathrm{PM}_{2.5}$ network is much sparser than the $\mathrm{PM}_{10}$ network (of 141 stations, 106 measure $\mathrm{PM}_{10}$ and 51 measure $\mathrm{PM}_{2.5}$). The data are partially heterotopic, which the model handles without modification. Let $i=1,2$ index the pollutants and $j=1,2$ the latent components:
\begin{align}
  \log y_i(\bm s, t) &= \bm x(\bm s, t)'\bm\beta_i + \sum_{j=1}^{2} W_{ij}\, \bm\psi_{R_j}(\bm s)'\, \bm z_j(\mathcal{V}_{R_j}, t) + \epsilon_i(\bm s, t), \label{eq:agri_obs}\\
  \bm z_j(\mathcal{V}_{R_j}, t) &= f_j\, \bm z_j(\mathcal{V}_{R_j}, t-1) + \bm\eta_j(\mathcal{V}_{R_j}, t), \label{eq:agri_state}
\end{align}
where $\bm x(\bm s, t)$ contains the intercept, station altitude, three season dummies, rain, and the standardised 2\,m temperature, wind speed, maximum boundary-layer height, total precipitation, relative humidity, high vegetation index, and total $\mathrm{NH}_3$ and $\mathrm{NO}_x$ emissions. The error terms are $\epsilon_i(\bm s,t) \sim \mathcal{N}(0, \sigma^2_i)$, and $\bm\eta_j(\mathcal{V}_{R_j}, t) \sim \mathcal{N}(\bm 0, \bm Q_j(\kappa_j))$ is independent across components. Relative to Section~\ref{sec:casestudy1}, the parameters are stacked as $\bm\beta = \operatorname{stack}(\bm\beta_{\mathrm{PM}_{10}}, \bm\beta_{\mathrm{PM}_{2.5}})$ and $\bm\sigma^2 = (\sigma^2_1, \sigma^2_2)'$; $\bm W$ is a $2 \times 2$ matrix, and the latent process has two components, each with its own autoregressive coefficient $f_j$, scale $\kappa_j$ and mesh of $R_j$ vertices.

The matrix $\bm W$ makes this a linear coregionalisation model: each pollutant is a combination of both independent components, which induces the cross-correlation between the pollutants. For sites $\bm s$ and $\bm s'$ at time $t$,
\begin{equation}
  \operatorname{Cov}\bigl(\log y_1(\bm s, t), \log y_2(\bm s', t)\bigr) = \sum_{j=1}^{2} W_{1j} W_{2j}\, \bm\psi_{R_j}(\bm s)' \operatorname{Var}[\bm z_j(\mathcal{V}_{R_j}, t)]\, \bm\psi_{R_j}(\bm s'),
\end{equation}
so an estimate of $\bm W$ with a dominant diagonal indicates weak dependence between the pollutants.

The data are loaded and projected to UTM zone 32N (EPSG:32632), restricted to 2019--2020, and cleaned of values at or below $1\,\mu\mathrm{g}/\mathrm{m}^3$ before the log transformation; stations above 620\,m are removed following \citet{rodeschini2024scenario}. The domain is the convex hull of the observed locations, buffered by 1\,km so that stations on the hull boundary are retained:
\begin{CodeChunk}
\begin{CodeInput}
import numpy as np
import jax.numpy as jnp
import geossm.datasets as datasets
from geossm.covmodel import SPDEApproxCov, buildMesh2d
from geossm.stmodel import LRStateSpaceModel as lrssm, FitOptions
from shapely.ops import unary_union

agri = datasets.load_dataset("agrimonia", return_geometry=False)
agri = agri.to_crs(epsg=32632)

## restrict to 2019-2020
agri = agri[(agri["time"].dt.year >= 2019) & (agri["time"].dt.year <= 2020)]
agri_points = agri.copy()

## set values at or below 1 microgram/m3 to missing
for col in ["AQ_pm10", "AQ_pm25"]:
    agri_points.loc[agri_points[col] <= 1, col] = np.nan

## preprocessing of some covariates
def get_season(d):
    return ({12: "Winter", 1: "Winter", 2: "Winter", 3: "Spring", 4: "Spring",
             5: "Spring", 6: "Summer", 7: "Summer", 8: "Summer"}
            .get(d.month, "Autumn"))
def rain(p):
    return "Rain" if p > 1e-3 else "No Rain"
thr = 620
agri_points = agri_points[agri_points["Altitude"] <= thr].copy()
agri_points["season"] = agri_points["time"].apply(get_season)
agri_points["rain"] = agri_points["WE_precipitation_t"].apply(rain)

domain = unary_union(agri_points["geometry"]).convex_hull.buffer(1e3)

\end{CodeInput}
\end{CodeChunk}

Next, we create the multivariate model. It takes one formula and one domain per response variable. \class{LRStateSpaceModel} builds the design matrix of each formula separately, so each pollutant has its own sites and regression coefficients. We pass the whole dataset; sites where a pollutant is never observed are dropped from its block, as are stations outside the domain, leaving 101 sites for $\mathrm{PM}_{10}$ and 49 for $\mathrm{PM}_{2.5}$. The model runs in single precision:

\begin{CodeChunk}
\begin{CodeInput}
rhs = """1 + Altitude + season + rain + 
standardize(WE_temp_2m) + standardize(WE_wind_speed_10m_max) + 
standardize(WE_blh_layer_max) + standardize(WE_rh_mean) + 
standardize(LA_hvi) + standardize(EM_nh3_sum) + 
standardize(EM_nox_sum) + standardize(WE_tot_precipitation)"""

formulas = ["np.log(AQ_pm10) ~ " + rhs, "np.log(AQ_pm25) ~ " + rhs]

model = lrssm(
    agri_points, formulas,
    verbose=True, domain=[domain, domain], dtype=jnp.float32, backend="gpu")
\end{CodeInput}
\end{CodeChunk}

\begin{figure}[h]
    \centering
    \includegraphics[width=\linewidth]{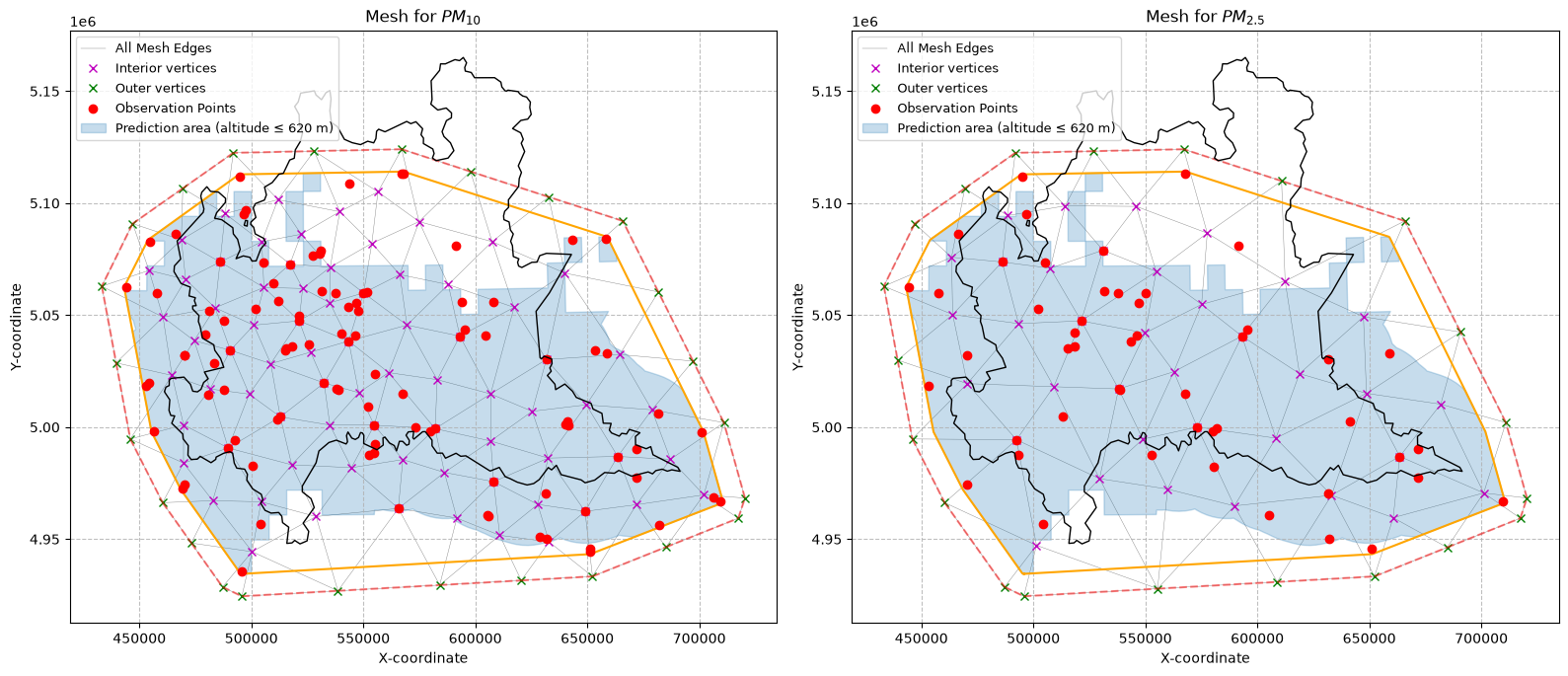}
    \caption{Low-rank meshes (pink crosses) of the two latent components over Lombardy (black solid line) with \code{lowrank=0.75}: the mesh built from the $\mathrm{PM}_{10}$ stations (left) and the one built from the $\mathrm{PM}_{2.5}$ stations (right). Outer mesh vertices are green and observed points are red dots.}
    \label{fig:mesh_agri}
\end{figure}

The discretised meshes are built from \code{model.points}, which holds one array of site coordinates per response variable. Each mesh follows the density of one pollutant's network, with \code{lowrank=0.75} and a 10\,km outer buffer; Figure~\ref{fig:mesh_agri} shows the resulting meshes. Because \fct{buildMesh2d} trades the vertex budget off against the element-shape constraints, the meshes have $R_1 = 75$ and $R_2 = 36$ inner vertices (targets 76 and 37), i.e., an effective rank of $111/150 = 0.74$.

\begin{CodeChunk}
\begin{CodeInput}
from geossm.covmodel import buildMesh2d

names = ["AQ_pm10", "AQ_pm25"]
cov_funs = {(name): None for name in names}

for pt, n in zip(model.points, names):
    points = pt
    mesh_io, poly = buildMesh2d(points, lowrank=0.75, gradation=1.5,
        domain = domain, offset=1e4, anchor_spacing=1.1, eps=0.05)

    # build the latent covariance function on the mesh
    cov_fun = SPDEApproxCov(latlon=False).setup(mesh_io, domain=[domain])
    cov_funs[n] = cov_fun
    
\end{CodeInput}
\end{CodeChunk}

Finally, we attach the two covariance functions, one per latent component, and fit the model:
\begin{CodeChunk}
\begin{CodeInput}
from geossm.stmodel import FitOptions

# Setup the model with the covariance functions
model = model.setup(cov_fun=[cov_funs["AQ_pm10"], cov_funs["AQ_pm25"]])

# Set the options for the fitting procedure
opt = FitOptions(max_iter=100, tol_relat=1e-4)
results = model.fit(options=opt)

\end{CodeInput}
\end{CodeChunk}

The model has 38 free parameters: 28 regression coefficients, two variances, four loadings, two autoregressive coefficients and two scales. The EM algorithm stopped after 68 iterations in about 31.6 seconds on the GPU backend (using the compilation cache), with the Kalman filter and smoother accounting for most of the time.

Standard errors are computed separately, because they require the Hessian of the observed log-likelihood with respect to all free parameters (Section~\ref{sec:vcov}). The summary then reports them, together with the $t$-values, the $p$-values and the confidence intervals. The \code{to\_latex()} method returns the estimates as a \code{booktabs} table:
\begin{CodeChunk}
\begin{CodeInput}
results.compute_cov_params()
print(results.summary()) # print(results.to_latex())
\end{CodeInput}
\end{CodeChunk}

Table~\ref{tab:agri_results} collects the estimates. As expected, $\hat{\bm W}$ shows strong $PM_{10}$-$PM_{2.5}$ correlation. The confidence intervals of $\sigma^2_i$, $f_j$ and $\kappa_j$ are computed on the transformed scales of Section~\ref{sec:vcov} and are therefore not symmetric. 

\begin{table}
\centering
\begin{tabular}{lrr}
\toprule
Parameter & AQ\_pm10 & AQ\_pm25 \\
\midrule
\multicolumn{3}{l}{\emph{Regression coefficients, estimate (standard error)}} \\
Intercept & 3.201 (0.061) & 2.740 (0.068) \\
season[T.Spring] & -0.102 (0.085) & -0.088 (0.096) \\
season[T.Summer] & -0.136 (0.083) & -0.124 (0.093) \\
season[T.Winter] & 0.444 (0.082) & 0.526 (0.092) \\
rain[T.Rain] & -0.005 (0.005) & -0.001 (0.007) \\
Altitude & -0.001 ($<$0.01) & -0.001 ($<$0.01) \\
WE\_temp\_2m & -0.006 (0.013) & -0.056 (0.016) \\
WE\_wind\_speed\_10m\_max & -0.039 (0.004) & -0.056 (0.004) \\
WE\_blh\_layer\_max & -0.083 (0.007) & -0.088 (0.008) \\
WE\_rh\_mean & 0.065 (0.006) & 0.087 (0.008) \\
LA\_hvi & -0.041 (0.002) & -0.048 (0.005) \\
EM\_nh3\_sum & 0.075 (0.003) & 0.088 (0.005) \\
EM\_nox\_sum & -0.022 (0.002) & -0.027 (0.004) \\
WE\_tot\_precipitation & -0.060 (0.004) & -0.053 (0.005) \\
\addlinespace
\multicolumn{3}{l}{\emph{Measurement error and loadings}} \\
$\sigma^2_{e,i}$ & 0.039 ($<$0.01) & 0.049 ($<$0.01) \\
$W_{i1}$ & 0.255 (0.003) & 0.262 (0.004) \\
$W_{i2}$ & 0.085 (0.003) & 0.168 (0.001) \\
\midrule
 & Component 1 & Component 2 \\
\midrule
\multicolumn{3}{l}{\emph{Latent components}} \\
$f_j$ & 0.734 (--) & 0.838 (--) \\
$\kappa_j$ & $1.9\times10^{-5}$ ($<$0.01) & $3.5\times10^{-5}$ ($<$0.01) \\
Range $\sqrt{8}/\kappa_j$ ($km$) & 145 & 82 \\
Inner vertices $R_j$ & 75 & 36 \\
\midrule
\multicolumn{3}{l}{\emph{Fit, on the original scale}} \\
 & AQ\_pm10 & AQ\_pm25 \\
In-sample RMSE & 4.44 & 3.18 \\
\bottomrule
\end{tabular}
\caption{Estimates of the bivariate model of Eqs.~\eqref{eq:agri_obs}--\eqref{eq:agri_state} on the Agrimonia data, with standard errors in parentheses, and in-sample RMSE in $\mu\mathrm{g}/\mathrm{m}^3$. Standard errors for $f_j$ are not reported because, under the unweighted update, the observed information $\widehat{\mathcal{I}}$ is not positive definite in the $f$ directions.
}
\label{tab:agri_results}
\end{table}

Finally, we predict both pollutants on the Agrimonia dataset's regular grid, which shares the point data covariates at a pixel resolution of $0.1^\circ \times 0.1^\circ$; the grid is available from the Zenodo repository \citep{fassozenodo}. After being loaded as a \class{GeoDataFrame} and projected to EPSG:32632, we create additional columns \code{`rain'}, \code{`season'} and \code{`mask_altitude'} and  pass it to \code{get\_prediction}. Predictions refer to the transformed variables and are therefore on the \code{np.log} scale; \code{.back\_transform(g\_invs=[...])} takes one inverse function per response and maps them back to the original scale with the delta method (Appendix~\ref{app:back_transformation}), storing the results in the \code{*\_back\_list} attributes:
\begin{CodeChunk}
\begin{CodeInput}
import geopandas as gpd

## gridded Agrimonia data, available from Zenodo (as a .csv) 
## or from replication material (as a geopandas)
agri_grid = gpd.read_parquet("data/agri_grid.parquet", 
            engine="pyarrow").to_crs(epsg=32632)

## Add columns to the dataset
agri_grid['rain'] = agri_grid['WE_precipitation_t'].apply(rain)
agri_grid['season'] = agri_grid['time'].apply(get_season)
agri_grid['mask_altitude'] = agri_grid["Altitude"] <= thr
agri_grid = agri_grid[agri_grid['mask_altitude']].copy()


prediction = results.get_prediction(agri_grid, verbose=True)
prediction = prediction.back_transform(g_invs=[jnp.exp, jnp.exp])

## back-transformed PM10 predictions
y_pred = prediction.y_pred_back_list[0]
\end{CodeInput}
\end{CodeChunk}

\begin{figure}[h]
    \centering
    \includegraphics[width=\linewidth]{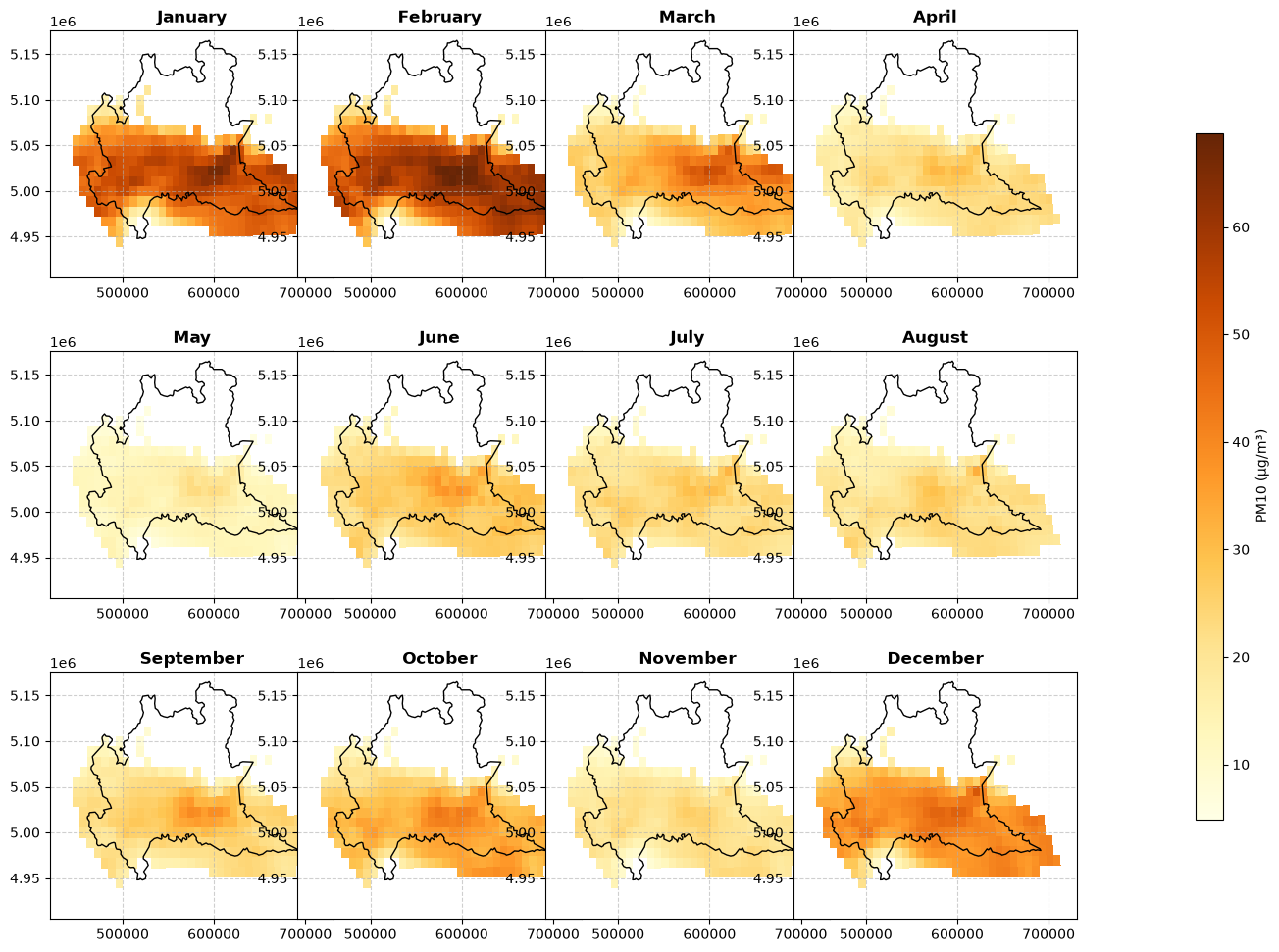}
    \caption{Monthly averages of predicted daily $\mathrm{PM}_{10}$ concentrations ($\mu\mathrm{g}/\mathrm{m}^3$) over Lombardy. The model is evaluated in areas below 620\,m altitude.}
    \label{fig:agri_pred}
\end{figure}

Predictions are restricted to points inside the domain that are covered by the latent field; the \code{.in\_support} attribute provides the corresponding mask. Figure~\ref{fig:agri_pred} shows monthly averages of the predicted $\mathrm{PM}_{10}$ concentrations. 

The complete case study is available with the package documentation, both as a \proglang{Python} script (\code{case_studies/LRSSM_agri_PM10_PM25.py}) and as a \proglang{Jupyter} notebook. To run it on a CPU or GPU machine, add the \code{backend = "cpu"} or \code{backend = "gpu"} argument when constructing the model.

\FloatBarrier

\section{Conclusion} \label{sec:conclusion}

This paper introduced \pkg{geossm} through two case studies: a univariate low-rank model for $\mathrm{PM}_{10}$ over Italy and a bivariate model for $\mathrm{PM}_{10}$ and $\mathrm{PM}_{2.5}$ over Lombardy. The case studies illustrate maximum likelihood estimation via the EM algorithm, Hessian-based inference and dynamic kriging for large data sets, and show that \pkg{geossm} handles multivariate and partially heterotopic responses, missing data, and transformed responses with back-transformation to the original scale. Since the numerical kernels are written in \pkg{JAX}, the same code runs on CPU, GPU or TPU without modification.

\pkg{geossm} is designed as a framework whose modular structure mirrors the statistical workflow of state-space modelling: data ingestion and validation, design-matrix construction, model specification and estimation. The filtering and smoothing machinery is shared through \class{StateSpaceModel}, so new models only need to supply the system matrices and the M-step. Version 3.0.1 requires \proglang{Python} $\geq 3.10$ and depends on \pkg{JAX}, \pkg{GeoPandas}, \pkg{patsy}, \pkg{SciPy}, \pkg{gstools}, \pkg{meshio}, \pkg{PyMFEM} and \pkg{Gmsh}. The package is MIT-licensed and hosted on GitHub (\url{https://github.com/jacopoRodeschini/geossm}), with documentation at \url{https://jacopoRodeschini.github.io/geossm/} and continuous integration that builds the documentation and runs the test suite.

Ongoing work pursues two extensions: spatio-temporal inference on linear networks \citep{chaudhuri2025enhanced}, replacing the planar FEM discretisation with one defined on graphs, and a hybrid formulation with nonparametric components, which increases flexibility and broadens the range of applications. A further natural direction is areal data, where the process is defined on a discretised spatial support such as municipalities and its dependence is modelled through conditional or simultaneous autoregressive (CAR/SAR) structures or spatiotemporal volatility models \citep{otto2025spatial}; the shared state-space and EM machinery already supports general latent precision matrices, so the main modification would be to the spatial covariance component.

\bibliography{refs}

\newpage

\begin{appendix}

\section{Computational environment and installation}\label{app:env}
All results in this paper were obtained with \pkg{geossm}~3.0.1 on a Linux workstation with an AMD EPYC~7302 CPU (32 cores) and an NVIDIA RTX PRO 6000 Blackwell GPU with 96\,GB of memory (driver NVIDIA-SMI 620.70.06, CUDA~13).

The release version is installed from PyPI with \code{pip install geossm}. To reproduce the environment used here, the repository provides a \proglang{conda} recipe (\code{environment.yml}) that installs the native geospatial and meshing libraries from \code{conda-forge} and \pkg{geossm} itself, with its test and interactive extras, via \code{pip}; the supported version ranges are declared in \code{pyproject.toml}:
\begin{Code}
git clone https://github.com/jacopoRodeschini/geossm.git
cd geossm
git checkout v3.0.1
conda env create -f environment.yml
conda activate geossm
pip install -U "jax[cuda12]"   # GPU only
\end{Code}

The last line replaces the CPU build of \pkg{JAX} with the CUDA build and is needed only for the GPU backend. A \proglang{conda}-free alternative based on \code{uv} is described in the repository \code{README}. The replication scripts are \code{examples/benchmark\_SSM\_GPU.py} (Figure~\ref{fig:gpu_cpu_filter}), \url{case\_studies/LRSSM \_grins\_PM10\_benchmark.py} (Section~\ref{sec:casestudy1}) and \url{case\_studies/LRSSM\_agri\_PM10\_PM25.py} (Section~\ref{sec:case_study_2}).

\section{Prediction, back transformation and aggregate over polygons}
\label{app:back_transformation}
For a transformed response $g(y(\bm s,t))$ with inverse $h=g^{-1}$, predictions are mapped back to the original scale with the second-order delta method, $\mathrm{E}[h(Y)] \approx h(\mu) + \tfrac12 h''(\mu)\,\sigma^2$. Predictions on a dense set of points can also be averaged over polygons to address the change of support: if $\bm M$ is the matrix averaging the prediction sites within each polygon, the areal mean is $\bm M \hat{\bm y}(t)$ and its standard deviation is $\sqrt{\operatorname{diag}(\bm M \bm \Sigma_{\hat{\bm y}}(t) \bm M')}$, which accounts for the covariance between sites. The corresponding methods are \code{.back\_transform()} and \code{.to\_poly()}.

\section{Mesh construction algorithm} \label{app:mesh}

This appendix describes \fct{buildMesh2d}. Let $D$ be the domain of interest, with area $|D|$, and let $R$ be the vertex budget in $D$. The element size at $\bm s$ follows the Persson--Strang \citep{persson2004simple} sizing function
\begin{equation}
  h(\bm s) = \gamma\, \rho_\omega(\bm s)^{-1/2}, \qquad
  \rho_\omega(\bm s) = (1 - \omega)\, \hat f(\bm s) + \omega / |D|,
  \label{eq:sizing}
\end{equation}
where $\hat f$ is the normalised intensity of \code{points} on $D$, $\omega \in (0, 1]$ is the uniform mixing weight \code{eps}, and $\gamma > 0$ is a global scale. The algorithm has the following steps.

\begin{enumerate}
  \item \emph{Intensity.} $\hat f$ is proportional to a Gaussian kernel estimate with Diggle's edge correction, $\hat\lambda(\bm s) = \sum_i k_b(\bm s - \bm s_i) / \int_D k_b(\bm s - \bm u)\,d\bm u$, computed by convolution on a background grid (\code{grid\_size}). The bandwidth $b$ defaults to Scott's rule (\code{bandwidth}). The user can pass any function through \code{intensity}, e.g., a fitted point-process intensity.

  \item \emph{Sizing.} A near-equilateral mesh with size field $h$ has about $(2/\sqrt3)\int_D h(\bm s)^{-2}\,d\bm s$ vertices in $D$, because an equilateral triangulation with edge $h$ has area $(\sqrt3/2)h^2$ per vertex. Since $\int_D \rho_\omega = 1$, taking $\gamma = \sqrt{2/(\sqrt3 R)}$ gives $R$ vertices.

  \item \emph{Gradation.} $h$ is replaced by the largest $g$-Lipschitz field below it \citep{persson2006mesh}, $h_g(\bm s) = \min_{\bm u} \{h(\bm u) + g\|\bm s - \bm u\|\}$, with $g$ the argument \code{gradation}, so that the ratio of the sizes of neighbouring elements is at most about $1 + g$. Outside $D$, in the \code{offset} buffer, the size is defined by this extension alone, capped at \code{outer\_ratio} times its largest value in $D$.

  \item \emph{Budget.} Gradation adds vertices, so $\gamma$ is corrected by the fixed-point iteration $\gamma \leftarrow \gamma\sqrt{N(\gamma)/R}$, first on the predicted count and then on the number $N(\gamma)$ of vertices in $D$ of the actual mesh, until it is within a relative tolerance \code{tol} of $R$ or \code{max\_iter} meshes have been generated.

  \item \emph{Meshing.} The Frontal-Delaunay algorithm of \pkg{Gmsh} meshes the buffered convex hull of $D$, with $h_g$ as a background size field. If it returns fewer than half of the vertices that the field predicts, which can happen when it misses small, fine regions of a steep field, the Delaunay algorithm is used instead.

  \item \emph{Anchoring} (only with \code{anchor\_spacing} $= a$). Before meshing, a subset $\mathcal{A}$ of \code{points} is chosen greedily, densest first, so that $\|\bm u - \bm u'\| \ge a\,(h_g(\bm u) + h_g(\bm u'))/2$ for $\bm u, \bm u' \in \mathcal{A}$, and every other eligible point is closer than that to a member of $\mathcal{A}$. The set $\mathcal{A}$ is embedded as fixed vertices, and \pkg{Gmsh} fills the rest of the domain. An eligible point $\bm s$ is then either a vertex or within $a\, h_g(\bm s) / (1 - ag/2)$ of one. Points too close to the mesh boundary are not eligible.
\end{enumerate}

Because $\rho_\omega \ge \omega/|D|$, Eq.~\eqref{eq:sizing} gives $\sup_D h \le \sqrt{2|D| / (\sqrt3\,\omega R)}$, which vanishes as $R \to \infty$ (gradation only lowers $h$), while the ratio $\sup_D h / \inf_D h$ is bounded independently of $R$. A positive \code{eps} is therefore needed for the mesh to become arbitrarily fine everywhere in $D$.

\section{Finite element details} \label{app:fem}
This appendix describes how to instantiate the finite-element solver once the mesh has been built. \class{FEMSolver} takes a \code{meshio.Mesh} object and, optionally, the \pkg{shapely} polygons of the domain of interest, as opposed to the larger meshed area. It converts the mesh to an in-memory \pkg{PyMFEM} mesh, builds an order-1 $\mathcal{H}^1$ finite element space on it, and assembles the diagonal mass matrix $\bm C$ (from the $\langle \phi_i, 1\rangle$ inner products of the basis functions) and the stiffness matrix $\bm G$ (from $\langle \nabla\phi_i, \nabla\phi_j\rangle$) using the linear- and bilinear-form integrators of \pkg{PyMFEM}. The angles and areas of the triangles are computed on first access, or at construction with \code{stats=True}, in which case a warning is printed if the smallest angle in the mesh falls below $10^\circ$.

\class{SPDEApproxCov} extends the \class{Matern} class, but only \fct{precision} (as well as \code{.emp\_range}, \code{.sigma2k} and \fct{distance}) is redefined in terms of the FEM discretisation. The methods inherited unchanged from \class{Matern} (e.g., \fct{variogram}, \fct{covariance}, \fct{correlation}, \fct{spectrum} and \fct{spectral\_density}) describe the nominal, stationary, infinite-domain Mat\'ern process that this SPDE approximates, using \code{rescale} as $\kappa$. They are exact only in the far interior of the mesh, away from the boundary, and they do not reflect the Schur complement of \code{.precision(marginal=True)}.

\section{Data handling rules} \label{app:data}

\class{DesignMatricesBuilder} applies the following rules:

\begin{itemize}
  \item the formula is evaluated on the columns as given, and \code{X} and \code{y} are cast to \code{dtype} afterwards; site coordinates are kept in double precision whatever the \code{dtype};
  \item naive timestamps are assumed to be UTC; time zone-aware ones are converted to it, and values that are not datetimes are coerced;
  \item timestamps must be regularly spaced (fixed steps, months, quarters or years), and the data can be restricted to a time window (\code{tmin}, \code{tmax}) or to a spatial \code{domain};
  \item among repeated (site, time) rows, the first one is kept, with a warning;
  \item the response must be numeric, and infinite values become missing, with a warning;
  \item sites whose response is never observed are dropped;
  \item missing or infinite covariates are kept in \code{X}; in \class{LRStateSpaceModel}, the corresponding observations are treated as missing in \fct{fit} and their fitted values are \code{NaN}, with a warning;
  \item prediction data in another CRS are re-projected to the training CRS, with a warning, and timestamps outside the training period are dropped, with a warning.
\end{itemize}

\section{JAX configuration} \label{app:jax}

The following settings are process-wide and must be set before JAX starts, i.e., at the top of a script:

\begin{CodeChunk}
\begin{CodeInput}
import os

## keep the GPU untouched (remove to use a GPU)
os.environ.setdefault("JAX_PLATFORMS", "cpu")
## on a GPU: allocate memory on demand instead of reserving 75% of it
os.environ.setdefault("XLA_PYTHON_CLIENT_PREALLOCATE", "false")
## reuse the compiled kernels across runs
os.environ.setdefault("JAX_COMPILATION_CACHE_DIR",
    os.path.expanduser("~/.cache/jax"))

import jax
## only for dtype=jnp.float64
jax.config.update("jax_enable_x64", True)
\end{CodeInput}
\end{CodeChunk}

With the default allocator, JAX reserves most of the GPU memory when its GPU backend starts, even for a model created with \code{backend="cpu"}. The first fit in a process spends most of its time compiling the kernels, and the persistent compilation cache reuses them across processes; it is keyed on the array shapes, among others, so a different dataset size or mesh compiles again. See \url{https://jacopoRodeschini.github.io/geossm/user_guide/jax_configuration.html}.

\section{Summary of the public API}\label{app:api}

Table~\ref{tab:api} lists the main user-facing classes and functions; the complete reference, including constructors and attributes, is provided in the package documentation.

\begin{table}[h!]
\centering
\small
\begin{tabular}{lp{8.8cm}}
\toprule
Class or function & Main methods and attributes \\
\midrule
\code{geossm.datasets} & \fct{list\_datasets}, \fct{load\_dataset} \\
\class{DesignMatricesBuilder} & \code{.build()}, \code{.build\_predict()}, \code{.__call__()} \\
\class{DesignMatrices} & \code{.X}, \code{.y}, \code{.points}, \code{.timestamps}, \code{.summary()} \\
\class{FEMSolver} & \code{.mass}, \code{.stiff}, \code{.eval\_basis()}, \code{.plot\_mesh()}, \code{.summary()} \\
\class{SPDEApproxCov} & \code{.setup()}, \code{.precision()}, \code{.latent\_basis()}, \code{.emp\_range} \\
\fct{buildMesh2d}, \fct{buildMeshGrid2d} & Mesh construction from a vertex budget and an intensity field \\
\class{StateSpaceModel} & \code{.filter()}, \code{.smoother()}, \code{.estimate()}, \code{.predict()}, \code{.sim()}, \code{.set()}, \code{.summary()} \\
\class{StateSpaceResults} & Residual diagnostics and state/observation confidence intervals \\
\class{LRStateSpaceModel} & \code{.setup()}, \code{.fit()}, \code{.predict()}, \code{.sim()}, inherited filter and smoother \\
\class{LRStateSpaceResults} & \code{.rmse()}, \code{.mse()}, \code{.aic}, \code{.bic}, \code{.compute\_cov\_params()}, \code{.bse}, \code{.pvalues}, \code{.conf\_int()}, \code{.predict()}, \code{.get\_prediction()}, \code{.summary()} \\
\class{LRPredictionResults} & \code{.y\_pred}, \code{.Sigma\_y\_pred}, \code{.in\_support}, \code{.back\_transform()}, \code{.to\_geo()}, \code{.to\_poly()} \\
\bottomrule
\end{tabular}
\caption{Summary of the main classes and methods. The complete reference is in the package documentation.}
\label{tab:api}
\end{table}

\clearpage

\end{appendix}

\end{document}